\documentclass{aa}  
\usepackage{graphicx}
\usepackage[varg]{txfonts}
\usepackage[]{hyperref}

\usepackage{tablefootnote}
\usepackage{subfigure}
\usepackage[symbol]{footmisc}

\hypersetup{
    colorlinks=true,
    citecolor=blue,
    linkcolor=blue,
    filecolor=magenta,      
    urlcolor=cyan,
}

\usepackage{xcolor}

\usepackage{natbib}
\bibpunct{(}{)}{;}{a}{}{,} 

\usepackage{graphicx}
\usepackage[utf8]{inputenc}
\usepackage[english]{babel}
\usepackage{amsmath}
\usepackage{wasysym}
\usepackage{tabularx}
\usepackage{multirow}
\usepackage{booktabs}
\usepackage{amssymb}
\usepackage{rotating}
\makeatletter
\let\linenumbers\relax

\makeatother

\begin{document}

\title{Gravitational redshift analysis in galaxy clusters with GRAGAS}
\author{E. Maraboli\inst{1}
  \and C. Grillo\inst{1,2}
  \and A. Biviano\inst{3,4}
  \and P. Rosati\inst{5}
  \and L. Pizzuti\inst{6}
     }

\institute{Dipartimento di Fisica, Università degli Studi di Milano, Via Celoria 16, I-20133 Milano, Italy
  \and INAF -- IASF Milano, via A. Corti 12, I-20133 Milano, Italy
  \and INAF -- Osservatorio Astronomico di Trieste, via G.B. Tiepolo 11, 34143 Trieste, Italy
  \and IFPU -- Institute for Fundamental Physics of the Universe, via Beirut 2, 34014 Trieste, Italy
  \and Department of Physics and Earth Sciences, University of Ferrara, Via G. Saragat, 1, 44122 Ferrara, Italy
  \and Dipartimento di Fisica G. Occhialini, Università degli Studi di Milano Bicocca, Piazza della Scienza 3, I-20126 Milano, Italy
}

\abstract{We present a new method for the analysis of the gravitational redshift (GRS) signal in galaxy clusters, designed to rely on $\sim \, 10^3$ cluster members from targets with high virial masses  ($M_\mathrm{200c}\gtrsim 10^{15}M_\odot$) and high spectroscopic coverage. Current direct detection methods employ $\sim \, 10^5$ cluster members, averaging their line-of-sight (LOS) velocities in different radial bins. Instead, our new approach is sensitive to the whole GRS-induced distortion of a galaxy cluster projected phase-space (PPS), allowing us to achieve refined measurements of galaxy cluster virial quantities and to avoid biases that arise when the GRS is neglected. We introduce the Gravitational Redshift Analysis in GAlaxy clusters Software (\texttt{GRAGAS}), that performs the PPS dynamical analysis and realizes an indirect detection of the GRS signal through the comparison of two likelihoods, one estimated with the inclusion of the GRS signal itself, and another without. We validate the \texttt{GRAGAS} performances on multiple sets of mock massive 
galaxy clusters, with $10^3$ to $10^4$ member galaxies each. 
For each set of mocks, we performed a PPS dynamical analysis with \texttt{GRAGAS}, and we checked for a GRS indirect detection. In addition, we measured a positive bias in the estimation of velocity dispersion, occurring when analysing a GRS-distorted PPS with dynamical models that do not include the GRS effect. This could lead to a 5\% overestimate of $M_\mathrm{200c}$ (on average) and could also affect the estimate of velocity anisotropy. Moreover, with $\geq 1000$ cluster members, \texttt{GRAGAS} can constrain the parameters of the $M_\mathrm{200c}-c_\mathrm{200c}$ relation better than models that do not include the GRS effect, reducing the confidence intervals by $\sim \, 40\%$. In the high-precision cosmology era, the \texttt{GRAGAS} method represents a cutting-edge option to include GRS signal to obtain unbiased virial mass measurements of galaxy clusters, and refined calibrations of cosmological scaling relations.}

\maketitle

\section{Introduction} \label{sec.intro}
The gravitational redshift (GRS) effect is a well-known result of Einstein's general relativity \citep[GR, ][]{Einstein_1916_GR}, that predicts a shift in the frequency of a photon moving through a gravitational field. This feature has already been addressed experimentally in multiple situations: early probes are mostly of astrophysical nature, such as GRS measurements from the solar limbs \citep{Adam_1959_gravz_solarlimb, Blamont_1961_gravz_solar, Brault_1962_gravz_solar}, from binaries containing white dwarfs (e.g. Syrius B or 40 Eridani B, see \citealt{Popper_1954_gravzWD,McVittie_1965_GRandCosm_book,Greenstein_1967_gravzWD,Wiese_1971_gravzWD,Weinberg_1972_Grav_Cosm_book}), but also include ground-based experiments (e.g. \citealt{Pound_1960_gravzfromground}). The GRS was later investigated in the context of extragalactic sources, such as giant elliptical galaxies \citep{Stiavelli_1993_gravz_ellipticals} and, more recently, clusters of galaxies.

The galaxy cluster research branch on the GRS flourished in the last 30 years, together with the rapidly-growing availability of spectroscopic measurements from surveys (e.g. the Sloan Digital Sky Survey, SDSS, \citealt{York_2000_SDSS}), and in more recent times it developed into different and more specific topics. From the early '90s on, several authors published a robust theoretical framework of the GRS in galaxy clusters: \cite{Nottale_1982_gravztheory1,Nottale_1982_gravztheory2,Nottale_1983_gravztheory3, Nottale_1990_gravztheory_last} determined the expected GRS employing a vacuole model; a few years later, \cite{Cappi_1995_gravzclusters} computed the three-dimensional GRS profiles for some simulated clusters with a Hernquist profile for their total mass. The theoretical effort grew into more specific features of GRS, spanning from its effects on redshift space distortions \citep{Croft_2013_gravz_zspacedistorsions,Cai_2017_gravz_zspacedistorsions} to a comprehensive approach on all predictable GR effects concerning redshift measurements of cluster members \citep{Kaiser_2013_gravz_contributions,DiDio_2025_gravz_fullGR}.

On the observational side, \cite{Broadhurst_2000_gravzICM} tackled the problem by studying the effect that the GRS would have on the ICM spectral lines, while \cite{Kim_2004_gravzsimulations_clusters} investigated a possible detection method involving the peculiar velocity distribution of cluster members. This latter technique, which requires to stack a very high number of cluster member line-of-sight (LOS) velocities in the same projected phase-space (PPS), led to the first GRS detection by \cite{Wojtak_2011_gravzSDSS}. Their study revealed a radially dependent mean velocity displacement from 0 (i.e. the expected value in a galaxy cluster rest-frame), obtained through a refined averaging of $\sim 10^5$ cluster member LOS velocities in different radial bins. The model also included a parametrisation of the interlopers, since the high number of considered clusters did not allow for a dedicated members selection for each cluster. Their method became the standard one for following GRS analyses \citep[e.g.][]{Jimeno_2015_gravz, Mpetha_2021_gravzSPIDERS,Rosselli_2023_gravz}, which improved both the cluster member sample size and the theoretical modelling, as well as the handling of interlopers. These studies were mainly focused on exploiting the GRS signal as a probe for deviations from GR. For reference, the latest measurements by \cite{Rosselli_2023_gravz} employed a sample of 3058 clusters, with average redshift of $\langle z \rangle =0.25$ and with an average mass of $\langle M_\mathrm{500c}\rangle $\footnote{$M_{\Delta\mathrm{c}}$ corresponds to the total mass within a sphere of radius $R_{\Delta c}$, inside which the mean mass density is $\Delta$ times the value of the critical mass density of the Universe at the redshift of the cluster.} $ = 2.75 \times 10^{14}M_\odot$,  for a total of $49\,243$ cluster members. They obtained an average velocity displacement value $\langle\Delta_\mathrm{GRS}\rangle=(-11.4\pm3.3)$ $\mathrm{km \, s} ^{-1}$, consistent with GR predictions but in marginal disagreement with those of the considered f(R) model.

In this paper, we introduce a new method to account for the GRS signal, from a single cluster or from a stack, with a sample much smaller ($10^3$-$10^4$ galaxies) than those obtained by stacking a large number of clusters ($\sim10^4$-$10^5$, for $\sim10^5$ cluster members) from spectroscopic surveys, aiming to reduce the required number of cluster members for GRS detection. Our technique is designed to work on a sample of massive ($M_\mathrm{200c}\gtrsim10^{15} M_\odot$) galaxy clusters with high spectroscopic coverage, in order to maximise the GRS signal and to allow for using advanced techniques for cluster member selection and interloper identification (e.g. the \texttt{CLUMPS} algorithm from \citealt{Biviano_2021_GOGREEN&CLUMPS, Maraboli_2026_CLASHanisotropy}; the \texttt{DS+} method for substructure removal from \citealt{Benavides_2023_clustersubstructureDS+}). We do not divide the PPS in radial bins, as our method analyses the overall distortion induced by GRS on the PPS. The method is based on the comparison of two likelihoods, one obtained with a dynamical model that includes the GRS effect, and another without. From the comparison of the two likelihoods, we can test whether the model that includes the GRS effect is a better representation of the observables, and thereby infer the detection of the GRS effect.

We test our new method on different sets of mock galaxy clusters. Varying the number of cluster members, we aim to find a threshold over which the GRS detection is statistically robust. Moreover, we analyse with different methods the systematics of a dynamical analysis that does not account for GRS, and its potential impact on virial mass measurements.

The paper is structured as follows: in section \ref{sec.grstheory}, we summarise the theoretical aspects of the GRS effects in galaxy clusters and we introduce the $M_\mathrm{200c}$ overestimate bias; in section \ref{sec.clustergenerator}, we describe the mock galaxy cluster generator that we employ to validate our method; in section \ref{sec.methods}, we present our method for the GRS detection through likelihoods comparison; in section \ref{sec.results} we present the results of our work and we discuss them in and \ref{sec.discussion}; in section \ref{sec.conclusion} we summarise our work and draw our conclusions. Throughout the paper, we assume a flat $\Lambda$ cold dark matter cosmological model, in which the Hubble constant value is $H_0 = 70 \ \mathrm{km \, s} ^{-1} \ \mathrm{Mpc}^{-1}$ and the total matter density value is $\Omega_\mathrm{m}$ = 0.3.

\section{GRS distortion effects in a galaxy cluster PPS} \label{sec.grstheory}

In the weak field limit, the gravitational redshift, $z_\mathrm{GRS}$, experienced by a photon emitted in a gravitational potential, $\Phi(\vec{x})$, with wavelength $\lambda_\mathrm{em}$ at $\vec{x}=\vec{x}_\mathrm{em}$ and observed with wavelength $\lambda_\mathrm{obs}$ at $\vec{x}=\vec{x}_\mathrm{obs}$, is given by

\begin{equation}
    \label{eq.grsdef}
    z_\mathrm{GRS}=\frac{\lambda_\mathrm{obs}-\lambda_\mathrm{em}}{\lambda_\mathrm{em}}\approx\frac{\Phi(\vec{x}_\mathrm{obs})-\Phi(\vec{x}_\mathrm{em})}{c^2}.
\end{equation}

In a typical galaxy cluster analysis, Eq. \ref{eq.grsdef} becomes $z_\mathrm{GRS}(r)=[\Phi(+\infty)-\Phi(r)]/c^2$. Therefore, the observed spectrum of cluster members carries a GRS contribution that will affect the corresponding total redshift measurement. With usual galaxy cluster total mass and mass density scale radius values ($M_\mathrm{tot}\sim10^{15} \, M_\odot$, $r_\mathrm{S}\sim$ 1 Mpc), GRS values peak at $z_\mathrm{GRS}(r=0)\sim 10^{-4}$, or $cz_\mathrm{GRS}(r=0)\sim 60$ $\mathrm{km \, s} ^{-1}$.

Albeit this redshift (and observed rest-frame velocity) contribution is small with respect to the typical LOS velocity dispersion values for massive galaxy clusters ($\sigma_\mathrm{LOS}\sim 10^3$ $\mathrm{km \, s} ^{-1}$), previous studies \citep[e.g.][]{Wojtak_2011_gravzSDSS,DominguezRomero_2012_gravz,Jimeno_2015_gravz} managed to detect its signature. When cluster members redshifts are transposed to LOS velocities in the galaxy cluster rest-frame (i.e. the PPS), the mean projected GRS-induced velocity shift is \citep{Wojtak_2011_gravzSDSS}:

\begin{equation} \label{eq.projgrs}
\Delta_\mathrm{GRS}(R, r_0)=\frac{2}{c\Sigma(R)}\int_R^{+\infty}[\Phi(r)-\Phi(r_0)]\frac{\rho(r)r\mathrm{d}r}{\sqrt{r^2-R^2}},
\end{equation}
where $\rho(r), \Sigma(R)$ are, respectively, the 3D and projected total mass densities, $r_0$ is the reference radius with respect to which the GRS is measured in the cluster rest-frame, and $R$ is the projected radial coordinate.

This shift produces a measurable general distortion of the cluster member distribution in the PPS. The GRS distortion affects only the mean LOS velocity value in each radial bin, according to EQ \ref{eq.projgrs}, and does not involve the dispersion around such mean value. Moreover, the definition of a galaxy cluster rest-frame, typically made by assuming the mean cluster member redshift $\bar{z}$ or the BCG redshift $z_\mathrm{BCG}$ as the galaxy cluster cosmological redshift $z_\mathrm{cosm}$, heavily affects the PPS distortion and the value of $r_0$, as we show below (sect. \ref{subsec.meanzref} and \ref{subsec.BCGzref}). 

\subsection{Applied GRS for galaxy clusters} \label{sec.grsdist}
When considering GRS effects in the context of galaxy clusters' PPS, some additional factors have to be accounted for in order to understand the distortions that GRS brings to it. A crucial role is played by the definition of "rest-frame" for the considered cluster, as it impacts the relation between redshifts and measured LOS velocities.

The redshift $z$ of a cluster member, by definition, is given by
\begin{equation}
\label{eq.zdef}
1+z=\frac{\lambda_\mathrm{obs}}{\lambda_\mathrm{ref}}=\frac{\lambda_\mathrm{cosm}}{\lambda_\mathrm{ref}}\frac{\lambda_\mathrm{pot}}{\lambda_\mathrm{cosm}}\frac{\lambda_\mathrm{obs}}{\lambda_\mathrm{pot}}=(1+z_\mathrm{cosm})(1+z_\mathrm{GRS})\left(1+\frac{v_\mathrm{LOS}}{c}\right),
\end{equation}
where $\lambda_\mathrm{obs}$ is the wavelength emitted by the cluster member and $\lambda_\mathrm{ref}$ is the reference wavelength value here on Earth. For our purposes, we expanded this definition to show the different contributions of a) cosmological expansion, b) GRS, and c) proper motion of the cluster member.
In this equation, $\lambda_\mathrm{cosm}$ is the wavelength from the cluster member that would be measured if it were subject only to the Hubble flow in a flat FLRW metric (no GRS contribution, nor proper motion): therefore, $\lambda_\mathrm{cosm}/\lambda_\mathrm{rest}$ corresponds to the plain cosmological redshift $z_\mathrm{cosm}$.
Then, $\lambda_\mathrm{pot}$ is the wavelength from the cluster member that would be measured if it were subject to the Hubble flow, as before, and to the cluster gravitational field, but without any proper motion. Therefore, $\lambda_\mathrm{pot}/\lambda_\mathrm{cosm}$ corresponds to the GRS $z_\mathrm{GRS}$\footnote{From this definition, $z_\mathrm{GRS}$ is the gravitational redshift as seen from an observer at infinity with respect to the cluster member, which does not experience the galaxy cluster gravitational field.}.
Finally, $\lambda_\mathrm{obs}/\lambda_\mathrm{pot}$ corresponds to the proper motion $v_\mathrm{LOS}$ of the cluster member, as it would be seen inside the gravitational field and at the galaxy cluster redshift. After rearranging E \ref{eq.zdef}, we can explicit $z$ as
\begin{equation} \label{eq.zfull}
z=z_\mathrm{cosm}+(1+z_\mathrm{cosm})\left[z_\mathrm{GRS}+\frac{v_\mathrm{LOS}}{c}\right]+(1+z_\mathrm{cosm})\frac{v_\mathrm{LOS}}{c}z_\mathrm{GRS}.
\end{equation}

If we consider the reference values $z_\mathrm{cosm}\sim 10^{-1}$, $z_\mathrm{GRS}\lesssim 10^{-4}$, $v_\mathrm{LOS}z_\mathrm{GRS}c^{-1}\lesssim 10^{-6}$, we can rewrite Eq. \ref{eq.zfull} by neglecting  the smaller contributions to the total redshift: 

\begin{equation}
    \label{eq.z}
    z=z_\mathrm{cosm}+(1+z_\mathrm{cosm})\left[z_\mathrm{GRS}+\frac{v_\mathrm{LOS}}{c}\right].
\end{equation}

\subsection{Defining rest-frame velocities}
\begin{figure}
    \begin{subfigure}
    \centering 
    \includegraphics[width=\linewidth]{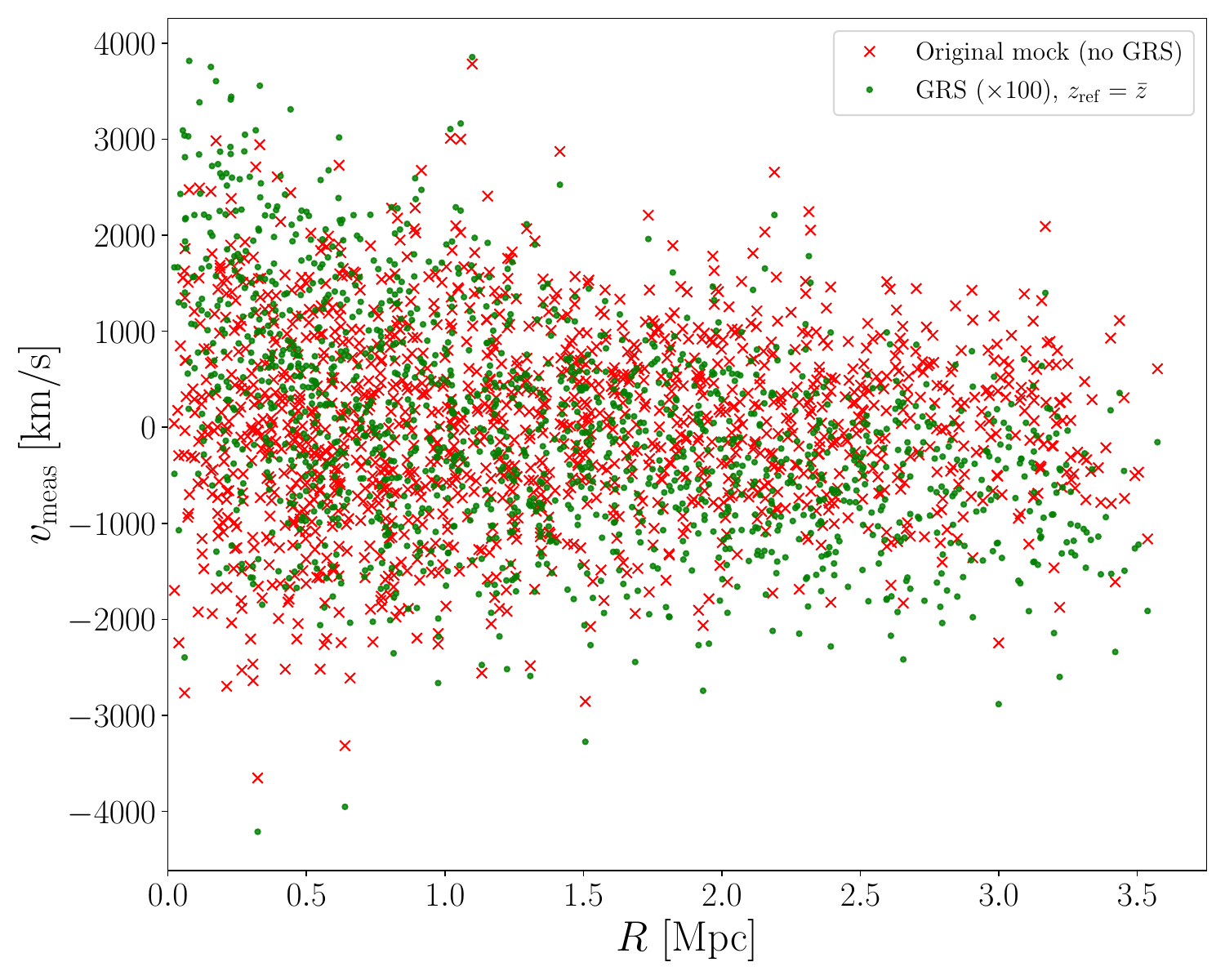}
    \end{subfigure} \\
    \begin{subfigure}
    \centering 
    \includegraphics[width=\linewidth]{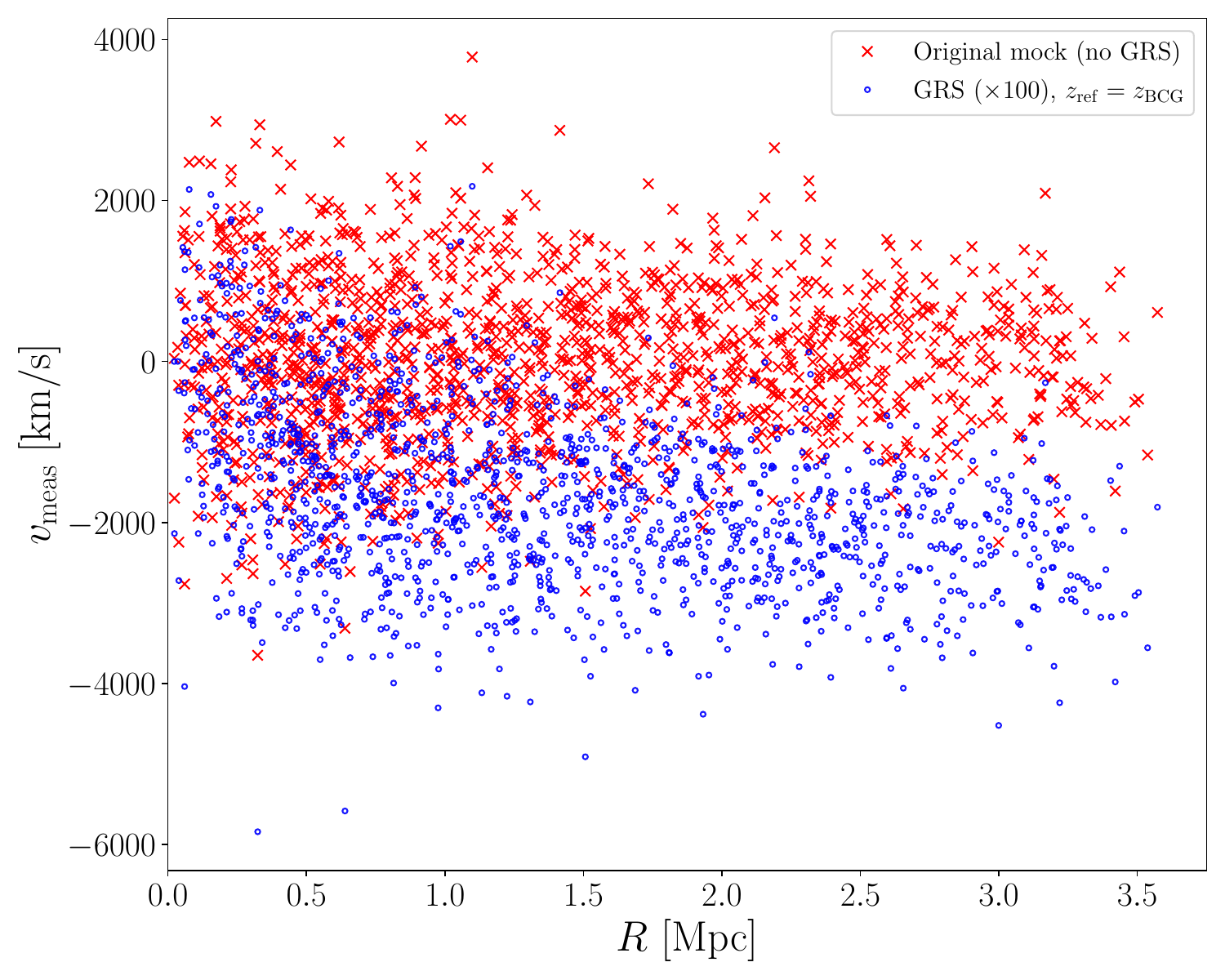}
    \end{subfigure} \\
    \caption{Amplified GRS distortion of a simulated 2500-member galaxy cluster PPS. The red crosses mark the cluster member positions in the PPS, obtained through the method presented in section \ref{sec.clustergenerator}, without GRS (hence implying $v_\mathrm{meas}=v_\mathrm{LOS}$). Top panel: comparison with the $z_\mathrm{ref}=\bar{z}$ case, where the GRS-distorted PPS is marked by the green dots. Bottom panel: comparison with the $z_\mathrm{ref}=z_\mathrm{BCG}$ case, where the GRS-distorted PPS is marked by the blue circles. The GRS contribution is amplified by a factor 100 for display purposes.}
    \label{fig.restframechoice}
\end{figure}

Since total redshifts are the observables, we want to find a way to connect them to the corresponding rest frame velocities. If we invert Eq. \ref{eq.zdef}, we obtain
\begin{equation} \label{eq.vmeasure2}
v_\mathrm{LOS}=v_\mathrm{meas}=c\frac{z-z_\mathrm{cosm}-(1+z_\mathrm{cosm})z_\mathrm{GRS}}{(1+z_\mathrm{cosm})(1+z_\mathrm{GRS})}.
\end{equation}
This equation, despite accounting for GRS, is practically impossible to use, since it would require to know the three-dimensional position of each cluster member to determine its $z_\mathrm{GRS}$. It is then necessary to neglect the GRS part, and return to the usual formula for measured LOS velocities
\begin{equation} \label{eq.vmeasure}
v_\mathrm{meas}=c\frac{z-z_\mathrm{cosm}}{1+z_\mathrm{cosm}}\equiv c\frac{z-z_\mathrm{ref}}{1+z_\mathrm{ref}}.
\end{equation}
This formula requires the knowledge of the cosmological redshift of the cluster, which becomes the reference redshift, $z_\mathrm{ref}$, for the cluster rest-frame, and it is usually determined in two main ways. The first is through the mean redshift of the cluster members, which is then assumed as the required cosmological redshift. The second is through the BCG redshift, and it is as well assumed as the required cosmological redshift. As we show in Figure \ref{fig.restframechoice}, the choice of one of these two methods is the true pivot point for the whole GRS analysis, since GRS plays a different role in the PPS distortion according to each method.

\subsection{Mean redshift as reference} \label{subsec.meanzref}
If we choose to employ the mean cluster member redshift $\bar{z}$ as $z_\mathrm{ref}$, we have to account for the presence of the GRS in this process. From Eq. \ref{eq.z}, we can write
\begin{equation} \label{eq.meanz}
\bar{z}\equiv\langle z\rangle=z_\mathrm{cosm}+(1+z_\mathrm{cosm})\langle z_\mathrm{GRS} \rangle,
\end{equation}
where we assume that in the galaxy cluster rest-frame $\langle v_\mathrm{LOS} \rangle=0$. Hence, if we substitute Eqs. \ref{eq.z} and \ref{eq.meanz} in Eq. \ref{eq.vmeasure}, we obtain
\begin{multline} \label{eq.vmeasmean}
v_\mathrm{meas}=\frac{1+z_\mathrm{cosm}}{1+\bar{z}}\left[z_\mathrm{GRS}-\langle z_\mathrm{GRS} \rangle +\frac{v_\mathrm{LOS}}{c}\right]c\approx \\ \approx c(z_\mathrm{GRS}-\langle z_\mathrm{GRS} \rangle) +v_\mathrm{LOS},
\end{multline}
since $(1+z_\mathrm{cosm})/(1+\bar{z})\approx 1$. From this last equation, we obtain that the measured velocities will differ from the actual proper motion velocities along the LOS. 
Since through Eq. \ref{eq.vmeasmean} we compute the LOS velocities in the galaxy cluster rest frame, we can see that also the GRS is brought into a reference frame that is different from ours (observers at infinity): the reference for $z_\mathrm{GRS}$ is given by $\langle z_\mathrm{GRS} \rangle$. This can be directly related to the rest-frame reference radius $r_0$ in the projected vision of the GRS shift: $c(z_\mathrm{GRS}-\langle z_\mathrm{GRS} \rangle)=\Delta \Phi /c$ is exactly the GRS term in Eq. \ref{eq.projgrs}. We also note that the mean $v_\mathrm{meas}$ value is $\langle v_\mathrm{meas}\rangle=0$. 

\subsection{BCG redshift as reference}
\label{subsec.BCGzref}
If we assume $z_\mathrm{BCG}=z_\mathrm{ref}$, the situation radically changes from the previous scenario. In this case, resuming Eqs. \ref{eq.zdef} and \ref{eq.zfull}, we have to recall that 
\begin{multline}
1+z_\mathrm{BCG}=(1+z_\mathrm{cosm})(1+z_\mathrm{GRS}^\mathrm{max})\left(1+\frac{v_\mathrm{BCG}}{c}\right) \, \Rightarrow \\ \Rightarrow \, z_\mathrm{BCG}=z_\mathrm{cosm}+(1+z_\mathrm{cosm})\left[z_\mathrm{GRS}^\mathrm{max}+\frac{v_\mathrm{BCG}}{c}\right].
\end{multline}
Following an observation-supported common prescription \citep[e.g.][]{Bonamigo_2018_RXCJ2248_M0416_M1206,Caminha_2016_AS1063}, we assumed that the BCG is located at the very bottom of the galaxy cluster potential well, and consequently its GRS is maximum (represented by $z_\mathrm{GRS}^\mathrm{max}$). Anyway, the unlikely departure of the BCG from the centre (if we assume a displacement not greater than $\sim100$ kpc in a galaxy cluster with virial mass $\sim 10^{15}M_\odot$) would introduce an error on $z_\mathrm{GRS}^\mathrm{max}$ which is $\lesssim 10^{-5}$, hence negligible with respect to the expected values of $z_\mathrm{GRS}^\mathrm{max}\sim10^{-4}$. We can rewrite the rest-frame velocity of the cluster members (Eq. \ref{eq.vmeasure}) as
\begin{multline} \label{eq.vmeasbcg}
v_\mathrm{meas}=\frac{c(z_\mathrm{GRS}-z_\mathrm{GRS}^\mathrm{max})+v_\mathrm{LOS}-v_\mathrm{BCG}}{(1+z_\mathrm{GRS}^\mathrm{max})(1+v_\mathrm{BCG}/c)}\approx \\ \approx c(z_\mathrm{GRS}-z_\mathrm{GRS}^\mathrm{max})+v_\mathrm{LOS}-v_\mathrm{BCG},
\end{multline}
since $(1+z_\mathrm{GRS}^\mathrm{max})(1+v_\mathrm{BCG}/c)\approx 1$.

From this last equation, it is clear that, if we assume $z_\mathrm{BCG}=z_\mathrm{ref}$, the shift of every LOS velocity distribution from a null-mean Gaussian is given by $c(z_\mathrm{GRS}-z_\mathrm{GRS}^\mathrm{max}-v_\mathrm{BCG}/c)$. In this shift, with respect to the previous case, in addition to GRS there is also the LOS velocity of the BCG. This makes $\langle v_\mathrm{meas}\rangle\approx c(\langle z_\mathrm{GRS}\rangle - z_\mathrm{GRS}^\mathrm{max})-v_\mathrm{BCG}$.

\subsection{GRS and overestimate bias of $M_\mathrm{200c}$} \label{subsec.massbias}
The analysis of GRS effects, besides being a direct probe for alternative gravity theories, represents a crucially refined interpretation of the PPS cluster member distribution. The GRS-induced distortion, if not accounted for with a dedicated model, introduces a bias on the dynamical measurement of a galaxy cluster virial mass. Traditional PPS analysis methods neglect the GRS term in Eq. \ref{eq.zdef}, and they assume that $v_\mathrm{meas}=v_\mathrm{LOS}$. This implies that the velocity distribution of cluster members in the PPS has mean value of zero at any projected radius, as a consequence of spherical symmetry and relaxation. 

Let us consider such a distribution, $\Xi_1(R, v_\mathrm{1})$, of cluster member measured velocities $v_1 : \forall R>0, \mathbb{E}(v_\mathrm{1})\propto\int_{-\infty}^{+\infty} v_\mathrm{1}\Xi_1 \mathrm{d}v_1 =0$, and a GRS-including distribution, $\Xi_2(R, v_\mathrm{2}, \Delta_\mathrm{GRS})$, with $v_2 : \forall R>0, \mathbb{E}(v_\mathrm{2})\propto\int_{-\infty}^{+\infty} v_\mathrm{2}\Xi_2 \mathrm{d}v_2 =\Delta_\mathrm{GRS}(R)$. At any radius, we consider $\Xi_2(R, v_2, \Delta_\mathrm{GRS})\equiv \Xi_2(R, v_1 + \Delta_\mathrm{GRS}, \Delta_\mathrm{GRS})$.  Given these sets of velocities, we can show that analysing the $v_2$ distribution with a model that assumes $\Xi_1$ instead of $\Xi_2$ introduces an important bias that could lead to an overestimate of the virial mass. At any projected radius $R$, the velocity dispersion will be 
\begin{equation}
    \sigma_2^2=\sigma_1^2\propto \int_{-\infty}^{+\infty}[v_\mathrm{1}-\mathbb{E}(v_\mathrm{1})]^2\Xi_1\mathrm{d}v_1= \int_{-\infty}^{+\infty}[v_\mathrm{2}-\mathbb{E}(v_\mathrm{2})]^2\Xi_2\mathrm{d}v_2 ,
\end{equation}
where the equalities follow from the considerations about Eq. \ref{eq.vmeasmean}. However, analysing $\{v_\mathrm{2, i}\}_{i=1}^N$ through $\Xi_1$ implies that
\begin{multline}
    \Tilde{\sigma}_2^2 = \frac{1}{\mathcal{N}}\int_{-\infty}^{+\infty}[v_\mathrm{2}-\mathbb{E}(v_\mathrm{1})]^2\Xi_1\mathrm{d}v_2 = \\
    =\frac{1}{\mathcal{N}}\int_{-\infty}^{+\infty}[v_\mathrm{1}+\Delta_\mathrm{GRS}]^2\Xi_1\mathrm{d}v_1 =\sigma_1^2+ \frac{\Delta_\mathrm{GRS}^2}{\mathcal{N}} \geq \sigma_1^2,
\end{multline}
where $\mathcal{N}$ is a positive normalisation factor. In this scenario, we note that $\Tilde{\sigma}_2^2=\sigma_1^2$ for no more than a single $R$ value (depending on $r_0$, this value could not even exist). With this simple proof, we showed that when GRS is present in the cluster member data, but it is not in the fiducial model, the measured velocity dispersion is $\Tilde{\sigma}_2^2$ instead of $\sigma_1^2$. Since at almost any projected radius $\Tilde{\sigma}_2^2 > \sigma_1^2$, then the measured value of a galaxy cluster virial mass can be biased towards values higher than the real one (see Sect.~\ref{sec:mvirexcess}).

\section{Mock data generation} \label{sec.clustergenerator}

We introduce a mock galaxy cluster generator to test the performances of the method that we present in the next section. Our simulation code is designed to produce isolated virialised and spherically symmetric galaxy clusters which follow the Jeans' equation, to build a mock PPS of them, and to mimic spectroscopic observations of the generated cluster members from different instruments.  The simulator follows the structure of the \texttt{ClusterGEN} code, first presented in \cite{Pizzuti_2019}, which requires as main inputs: 1) the desired number of cluster members $N_\mathrm{mem}$; 2) a parametrisation of the total mass profile $M(r)$; 3) the number density profile $\nu(r)$; 4) the velocity anisotropy profile $\beta(r)$. For the current tests, we employed the following profiles:
\begin{itemize}
    \item the Navarro-Frenk-White (NFW) profile \citep{NFW_1997_DMprofile} as $\nu(r)$, given by
    \begin{equation}
        \nu_\mathrm{NFW}(r)=\frac{\nu_\mathrm{0}}{\frac{r}{r_\nu}\left(1+\frac{r}{r_\nu}\right)^2} \, ;
        \label{eq.NFW}
    \end{equation}
    \item the Hernquist profile \citep{Hernquist_1990_profile} as $M(r)$, following the results by \cite{Maraboli_2025_virialquantities}, given by
    \begin{multline}
    M_\mathrm{H}(r)=M \frac{r^2}{(r_\mathrm{s}+r)^2}\, \Leftrightarrow \\
    \Leftrightarrow M_\mathrm{H}(r)=\frac{800}{3}\pi \rho_\mathrm{crit}(z)R_\mathrm{200c}(R_\mathrm{200c}+r_\mathrm{s})^2\left(\frac{r}{r+r_\mathrm{s}}\right)^2;
    \label{eq.hernmass}
    \end{multline}
    \item the generalised Tiret (gT) profile \citep{Tiret_2007_betamodel} as $\beta(r)$, given by
    \begin{equation}
        \label{eq.betagt}
        \beta(r)=\beta_0+(\beta_\infty-\beta_0)\frac{r}{r+r_\beta}.
    \end{equation}
\end{itemize}
Here $M$ is the total cluster mass, $\nu_\mathrm{0}$ is a characteristic density, $r_\nu$ and $r_\mathrm{s}$ are the scale radii of the corresponding profiles, while $\beta_0=\beta(r=0)$ and $\beta_\infty=\lim_{r\rightarrow + \infty}\beta(r)$. The second formulation of $M_\mathrm{H}(r)$ in terms of virial units \citep[see e.g.][]{Mamon_2019_WINGSanisotropy} contains the critical density of the Universe at a given redshift, $\rho_\mathrm{crit}(z)$. The scale radius $r_\beta$, following a common prescription (e.g. \citealt{Mamon_2013_MAMPOSSt}), is set to $r_\beta=r_\mathrm{s}/2=r_{-2}$, where $r_{-2}$ is the radius at which $\mathrm{d}\ln\rho/\mathrm{d}\ln r =-2$.

\subsection{Cluster members generation} \label{subsec.mebergen}

First, from $N_\mathrm{mem}$ and $\nu(r)$ the code generates the 3D position of each cluster member in spherical coordinates $(r, \vartheta, \varphi)$, by generating the radial coordinate $r$ of each cluster member according to $\nu (r)$ and the angular coordinates $\vartheta, \varphi$ according to a uniform distribution in $\cos \vartheta$ and $\varphi$. Second, the set of 3D cluster member velocities $(v_r, v_\vartheta, v_\varphi)$ are generated in spherical coordinates assuming a 3D Gaussian velocity function $f_\mathrm{v}$. While the most general way to build a simulated spherical system in dynamical equilibrium is to use six-dimensional distribution functions \citep[e.g.,][]{Vasiliev2019}, the choice of a Gaussian distribution is a common assumption that has been tested several times in the literature (see e.g.,~\citealt{Mamon_2013_MAMPOSSt, AguirreTagliaferro_2021_MAMPOSStvalidationNbodysim, Read_2021_MAMPOSStvalidationNbodysim,Pizzuti_2021}): 
\begin{equation}
    \label{eq.velfunc}
    f_\mathrm{v}(v_r, v_\vartheta, v_\varphi)=\frac{1}{\sqrt[3]{4\pi^2\sigma_r\sigma_\vartheta\sigma_\varphi}}\exp\left[-\frac{v_r^2}{2\sigma_r^2}-\frac{v_\vartheta^2}{2\sigma_\vartheta^2}-\frac{v_\varphi^2}{2\sigma_\varphi^2}\right].
\end{equation}
We also assume $\sigma_\vartheta=\sigma_\varphi$, implying that there are no streaming motions (e.g. no rotation, no mean radial streaming).

The radial component of cluster member velocities are extracted from a Gaussian distribution centred at 0 and with standard deviation $\sigma_r (r)$, given by \citep{GalacticDynamics,Mamon_2013_MAMPOSSt}:

\begin{equation}
    \label{eq.sigmar}
    \sigma^2_r(r)=\frac{1}{\nu(r)}\int_r^{+\infty}\exp\left[2\int_r^s\frac{\beta(t)}{t}\mathrm{d}t\right]\frac{GM(s)\nu(s)}{s^2}\mathrm{d}s.
\end{equation}

Then, we compute the other two velocity dispersions from the velocity anisotropy profile $\beta(r)=1-(\sigma_\vartheta^2+\sigma_\varphi^2)/2\sigma_r^2=1-\sigma_\vartheta^2/\sigma_r^2$, and we employ $\sigma_\vartheta=\sigma_\varphi$ to generate the two angular components of cluster member velocities.

\subsection{GRS application and PPS characterisation}

After the generation of the cluster member 3D positions and velocities, we assign them the gravitational redshift value, according to their radial distance from the centre of the total potential. With a Hernquist total mass profile, the GRS from Eq. \ref{eq.grsdef} is given by
\begin{equation}
    \label{eq.grstest}
    z_\mathrm{GRS}=\frac{GM_\mathrm{tot}}{c^2}\frac{1}{r+r_\mathrm{H}},
\end{equation}
where $M_\mathrm{tot}=\lim_{r\rightarrow +\infty} M_\mathrm{H}(r)$.

We compute the total redshift of each cluster member through Eq. \ref{eq.zfull} at a given $z_\mathrm{cosm}$. The LOS velocity of each cluster member is obtained by projecting the 3D velocities on a selected axis.

The last step of the generator is to produce the cluster member PPS. Since we want to reproduce a realistic measurement of the mock galaxy cluster, we employ Eq. \ref{eq.vmeasure} to obtain the measured LOS velocities $v_{\mathrm{meas}}$. The errors assigned to $v_{\mathrm{meas}}$ are then set as those of a specific spectroscopic facility (e.g. the Multi Unit Spectroscopic Explorer MUSE; \citealt{Bacon_2010_MUSEinstrument}) or a combination of different instruments. Once these errors are provided, the simulated rest-frame LOS velocities undergo a resampling process: for every LOS velocity, a new one is extracted from a Gaussian distribution, centred on the original velocity and with the corresponding error as standard deviation. This resampling process is meant to simulate the stochastic error of a redshift measurement, which will be present in the whole analysis.

\section{Methods} \label{sec.methods}

The traditional PPS binning analysis for GRS \citep[e.g.][]{Wojtak_2011_gravzSDSS,Jimeno_2015_gravz,Rosselli_2023_gravz} is only possible when very large samples of cluster members ($\sim 10^5$) are stacked in the same PPS, because of the very low uncertainties required to directly measure the mean velocity shifts. \cite{Kim_2004_gravzsimulations_clusters} showed that a smaller sample of cluster members would not allow for a direct GRS detection, as it was later confirmed by the first observational results. However, making GRS analysis available also for smaller samples of stacked cluster members, or even single rich clusters, can be highly beneficial to galaxy cluster dynamics as we explained in the previous sections.

To address this observational challenge, we opted for a forward modelling GRS detection technique, by considering the GRS-induced distortion of the cluster member PPS presented in section \ref{sec.grstheory} to infer the GRS contribution through a likelihood evaluation. 

As basic ansatz, we assume that every cluster member LOS velocity $v_\mathrm{LOS}$ in the galaxy cluster PPS belongs to the same distribution function $\Psi(R, v_\mathrm{LOS}, \Delta_\mathrm{GRS})$. Hence, when choosing a model for the 3D number density $\nu(r)$, the LOS velocity dispersion $\sigma^2_\mathrm{LOS}$,  $\Phi(r)$, and $\Delta_\mathrm{GRS}$, with a corresponding set $\vec{\theta}$ of free parameters, we can write the likelihood of the model as 
\begin{equation}
    \label{eq.generallik}
    \mathcal{L(\vec{\theta})}=\prod_{i=1}^{N_\mathrm{mem}}\Psi(R_i, v_{\mathrm{LOS},i}, \Delta_{\mathrm{GRS},i}, \vec{\theta}).
\end{equation}
Once $\vec{\theta}$ is optimised to fit the PPS cluster member distribution, this likelihood can be compared with a companion likelihood $\mathcal{L}'(\vec{\theta}')=\prod_{i=1}^{N_\mathrm{mem}}\Psi'(R_i, v_{\mathrm{LOS},i}, \vec{\theta}')$, which does not include a GRS contribution. 

This new approach allows for a non-binned evaluation of the GRS-induced PPS distortion, that is focused on comparing the likelihood of a model including GRS and other models not including it.

\subsection{GRS analysis with \texttt{GRAGAS}} \label{subsec.gragas}

We implement the presented method in the Gravitational Redshift Analysis in GAlaxy clusters Software (\texttt{GRAGAS}). \texttt{GRAGAS} performs a Monte Carlo Markov chain (MCMC) Bayesian analysis to sample the posterior probability distributions of the free parameters of a dynamical model that includes GRS. In \texttt{GRAGAS}, we assume that every cluster member LOS velocity in the galaxy cluster rest-frame belongs to a Gaussian distribution, with mean value $\mu=0$ and standard deviation $\sigma_\mathrm{LOS}$ given by \citep{GalacticDynamics,Mamon_2013_MAMPOSSt}:

\begin{equation}
    \label{eq.sigmalos}
    \sigma_\mathrm{LOS}^2=\frac{2}{N(R)}\int_R^{+\infty} \nu (r)\,\sigma_r^2(r)\left[1-\beta(r)\frac{R^2}{r^2}\right]\frac{r\,\mathrm{d}r}{\sqrt{r^2-R^2}},
\end{equation}
where $ N(R)$ is the projected number density profile, $\sigma_r^2(r)$ is the radial velocity dispersion profile from Eq. \ref{eq.sigmar}, and $\beta(r)$ is the velocity anisotropy profile. Although this parametrisation does not properly include the kurtosis induced by velocity anisotropy on the $v_\mathrm{LOS}$ distribution, through the tests reported in section \ref{subsec.likassumption} we assess that this assumption does not impact our final results. \texttt{GRAGAS} accounts for the GRS-induced PPS distortion described in Eq. \ref{eq.projgrs} as a shift in $\mu$. This property, combined with the initial Gaussian assumption, can be directly translated into a general PPS likelihood $\mathcal{L}_\mathrm{tot}$, which accounts for every cluster member measured LOS velocity $v_{\mathrm{meas}}$ and their corresponding errors $\varepsilon_v$:
\begin{multline}
    \label{eq.gragaslik}
    \mathcal{L}_\mathrm{tot}\left(r_0,\vec{\theta}\right)=\\
    =\prod_{i=1}^N\frac{1}{\sqrt{2\pi \sigma_{\mathrm{tot},i}^2\left(R_i,\vec{\theta}\right)}}\exp\left\{-\frac{[v_{\mathrm{meas},i}-\Delta_\mathrm{GRS}\left(R_i, r_0,\vec{\theta}\right)]^2}{2\sigma_{\mathrm{tot},i}^2\left(R_i,\vec{\theta}\right)}\right\},
\end{multline}
where $\sigma_{\mathrm{tot},i}^2\left(R_i,\vec{\theta}\right)=\sigma_\mathrm{LOS}^2\left(R_i,\vec{\theta}\right)+\varepsilon_{v,i}^2$. The so defined $\mathcal{L}_\mathrm{tot}$ can also be easily adapted to account for modified gravity theories, just by adjusting correspondingly the expected $\Delta_\mathrm{GRS}$ profile. Finally, the companion likelihood $\mathcal{L}_\mathrm{tot}'$, that acts as a benchmark to establish if GRS has been detected, can be easily obtained from Eq. \ref{eq.gragaslik} by setting $\Delta_\mathrm{GRS}=0$.

\texttt{GRAGAS} adopts parametric models for $\nu(r)$, $\beta(r)$, and for the total mass profile $M(r)$. The latter is directly involved in the evaluation of $\sigma^2_r(r)$ through Eq. \ref{eq.sigmar}. Currently, \texttt{GRAGAS} employs the same profiles as the galaxy cluster generator, i.e. NFW for $\nu(r)$, Hernquist for $M(r)$, gT for $\beta(r)$. Future improvements of the \texttt{GRAGAS} code are currently under development, where more models of $\nu(r)$, $\beta(r)$, and $M(r)$ will be added. Hence, the parameters fitted by \texttt{GRAGAS} are $R_\mathrm{200c}$, which enters the likelihood through Equations \ref{eq.hernmass}, \ref{eq.sigmar}, \ref{eq.sigmalos}, the scale radii $r_\mathrm{s}$ and $r_\nu$, the anisotropy parameters $\beta_0, \beta_\infty$, and the GRS-related parameter $r_0$. The scale density $\nu_0$ is not relevant to our analysis, since it cancels out through the projected number density in Equations \ref{eq.sigmar} and \ref{eq.sigmalos}.

\subsection{\texttt{GRAGAS} validation strategy} \label{subsec.validation}

Our validation strategy relies on different sets of mock galaxy clusters, and it aims to check the following three fundamental points:
\begin{itemize}
    \item \texttt{GRAGAS} must be able to recover the original parameters $\vec{\theta}_\mathrm{true}$ of the simulated galaxy clusters when using the GRS-including likelihood $\mathcal{L}_\mathrm{tot}$
    \item the maximum value of the fitted \texttt{GRAGAS} likelihood $\mathcal{L}_\mathrm{tot}(r_\mathrm{0, best},\vec{\theta}_\mathrm{best})=\max\{\mathcal{L}_\mathrm{tot}(r_\mathrm{0},\vec{\theta})\}$ must be higher than $\mathcal{L}_\mathrm{tot}'(\vec{\theta}_\mathrm{true})$
    \item the value of $\mathcal{L}_\mathrm{tot}(r_\mathrm{0, best},\vec{\theta}_\mathrm{best})$ must be higher than the maximum value $\mathcal{L}_\mathrm{tot}'(\vec{\theta}_\mathrm{best}')=\max\{\mathcal{L}_\mathrm{tot}'(\vec{\theta}')\}$ of the fitted companion likelihood with tight priors centred on the values of $\vec{\theta}_\mathrm{true}$.
\end{itemize}

The first condition ensures that \texttt{GRAGAS} works properly and that is able to analyse the dynamics of cluster members given their PPS. The following two points are checked only if this first request is accomplished.

The second condition is meant to test whether a GRS-including model is better (at least in terms of likelihood values) than a model that does not include it. For the purposes of this point, we also perform further checks with the Bayesian information criterion (BIC; \citealt{Schwartz_1978_BIC}) and the Akaike information criterion \citep[AIC; ][]{Akaike_1973_AIC} to assess the statistical robustness of this test. They both account for the likelihood values and the number of free parameters, $k$, in slightly different ways:
\begin{equation}
    \label{eq.BIC}
    \mathrm{BIC}=k\ln (N_\mathrm{mem})-2\ln \mathcal{L}(\vec{\theta}_\mathrm{best}),
\end{equation}
and
\begin{equation}
    \label{eq.AIC}
    \mathrm{AIC}=2k-2\ln \mathcal{L}(\vec{\theta}_\mathrm{best}),
\end{equation}

We employ them to assert whether \texttt{GRAGAS} offers significant advantages compared to dynamical models that do not include GRS. 

The third condition stands to 
prevent the code from finding local solutions for the free parameters posterior distribution that may be related to structural biases. We mainly refer to the virial mass overestimate bias from section \ref{subsec.massbias}.

\subsection{Validation sample}\label{subsec.valsample}

\begin{table}[]
    \centering
    \caption{Summary of tested galaxy cluster batches for the case $z_\mathrm{ref}=\bar{z}$.}
    \begin{tabular}{cccccc}
    \toprule
        $N_\mathrm{mem}$ & $M_\mathrm{200c}$ [M$_\odot$] & $r_\nu$ [Mpc] & $r_\mathrm{s}$ [Mpc] & $\beta_0$ & $\beta_\infty$ \\
    \midrule
        1000 & $2.57\times10^{15}$ & 0.82 & 1.54 & $-$0.33 & 0.95 \\
        1000 & $2.57\times10^{15}$ & 0.82 & 1.54 & 0 & 0 \\
        2500 & $2.57\times10^{15}$ & 0.82 & 1.54 & $-$0.33 & 0.95 \\
        5000 & $2.57\times10^{15}$ & 0.82 & 1.54 & $-$0.33 & 0.95 \\
        5000 & $1.14\times10^{15}$ & 0.82 & 1.4 & 0.4 & 0.9 \\
        $10\,000$ & $2.57\times10^{15}$ & 0.82 & 1.54 & $-$0.33 & 0.95 \\
    \bottomrule
    \end{tabular}
    \label{tab.clustergen}
    \tablefoot{Parameters adopted for each batch of 100 simulated galaxy clusters.}
\end{table}

In Table \ref{tab.clustergen} we list the characteristics of the simulated galaxy clusters, of which $N_\mathrm{mem}$ is the main parameter that we vary. For each configuration of galaxy cluster parameters, we generated a batch of 100 mock galaxy clusters to be fitted by \texttt{GRAGAS}.

We vary the number of cluster members in the range between 1000 and $10\,000$, to simulate both the single and rich galaxy cluster case and the stack of few, well sampled, galaxy clusters. The other cluster parameters for $\nu(r)$, $M(r)$, and $\beta(r)$ were inspired by galaxy clusters from the CLASH-VLT sample \citep{Rosati_2014_CLASH, Umetsu_2018_CLASHmassWL}: as we list in Table \ref{tab.clustergen}, we generated high mass ($M_\mathrm{200c}\gtrsim 10^{15}$ M$_\odot$) galaxy clusters with $r_\nu , r_{-2}\sim1$ Mpc, characterised by growing anisotropy profiles \citep{Biviano_2025_CLASHanisotropisingle, Maraboli_2026_CLASHanisotropy}. We set the cosmological redshift to $z_\mathrm{cosm}=0.348$ for all galaxy cluster batches, since it is representative of the parent CLASH-VLT sample. Nevertheless, the $z_\mathrm{cosm}$ value is not relevant at all for our analysis.

Errors on the simulated rest-frame LOS velocities are set to 15 $\mathrm{km \, s} ^{-1}$ within a square of 1 arcmin $\times$ 1 arcmin, that is centred on the cluster centre, and 100 $\mathrm{km \, s} ^{-1}$ elsewhere. This configuration simulates a typical MUSE pointing at the innermost cluster region, while the errors in the outer regions simulate a multi-object spectroscopic coverage.

For all mock sets, we selected $z_\mathrm{ref}=\bar{z}$ (see section \ref{subsec.meanzref}) as it is consistent with \texttt{GRAGAS} hypotheses and configuration. The high number of considered cluster members make $\bar{z}$ very likely to provide a correct measurement of $z_\mathrm{cosm}$ and to match the approximation of Eq. \ref{eq.vmeasmean}. Since our analysis focuses on fully relaxed galaxy clusters, we do not include the $z_\mathrm{ref}=z_\mathrm{BCG}$ case in our analysis, as it would be almost equivalent to the $z_\mathrm{ref}=\bar{z}$ case. In a virialised galaxy cluster, the BCG is expected to lie close to the bottom of the gravitational potential well and to have a negligible peculiar velocity with respect to the cluster rest frame \citep{Lauer2014}, thus making $z_\mathrm{BCG} \simeq \bar{z}$. This equivalence is also tested as it is an indicator of the cluster dynamical state \citep{Malumuth1992}. Moreover, selecting $z_\mathrm{ref}=z_\mathrm{BCG}$ would introduce an additional distortion to the PPS. From Eq. \ref{eq.vmeasbcg}, the approximation $(1+z_\mathrm{GRS}^\mathrm{max})(1+v_\mathrm{BCG}/c)\approx 1$ is subject to the value of $v_\mathrm{BCG}$, and it could potentially introduce a spurious homogeneous increase/decrease of $v_\mathrm{meas}$ values. Although this distortion is negligible, our focus on the weak GRS signal makes us prefer to avoid introducing further spurious signals.

\section{Results} \label{sec.results}

Our analysis succeeded in the validation of \texttt{GRAGAS} presented in section \ref{subsec.validation}, showing the advantages of including GRS to dynamical models. The variety of explored mock galaxy cluster configurations allowed us to check the robustness of \texttt{GRAGAS} dynamical analyses, as well as to assess the GRS detection feasibility.

\subsection{\texttt{GRAGAS} performance on dynamical analyses} \label{subsec.gragasdynanalysis}

\begin{figure*}
    \centering
    \includegraphics[width=\linewidth]{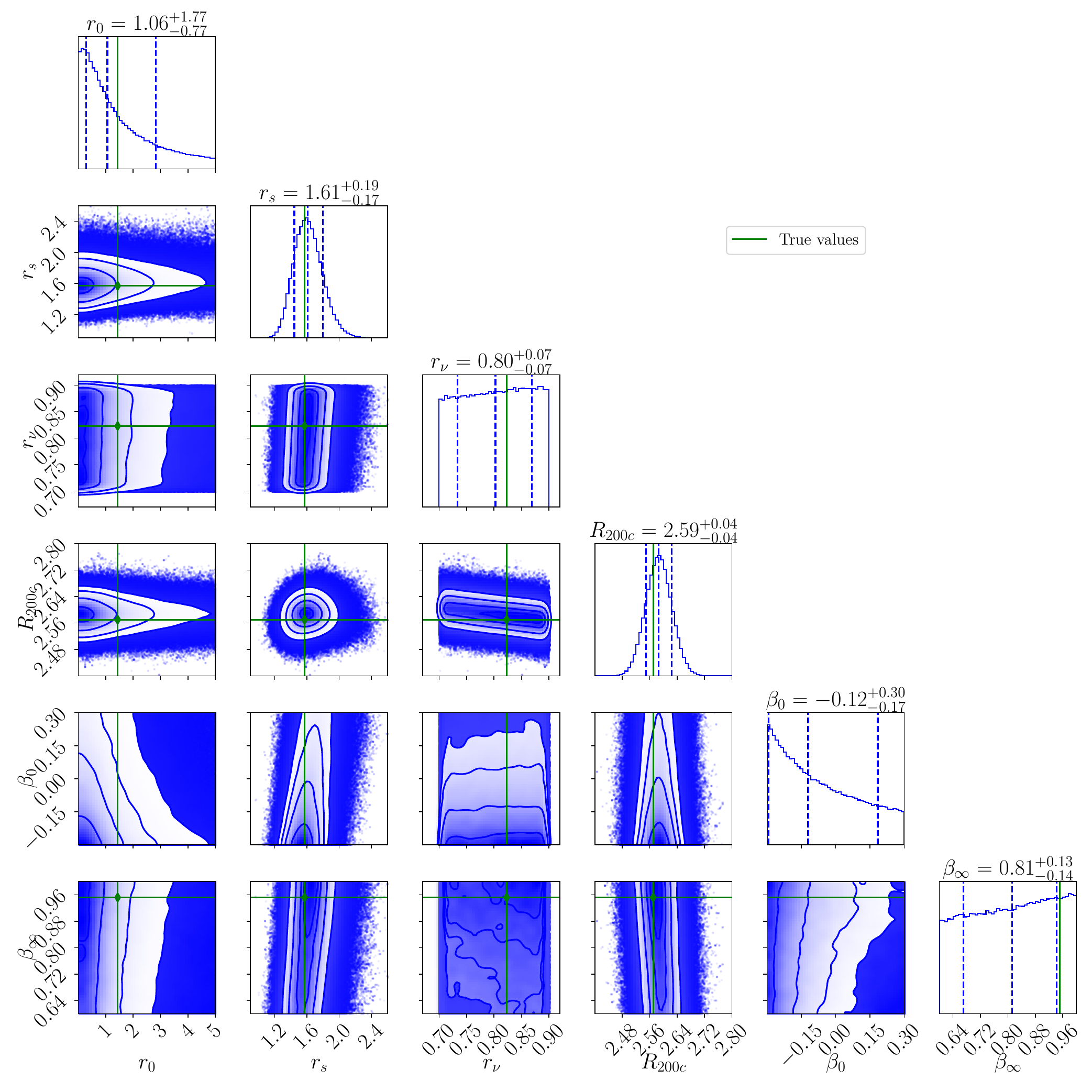}
    \caption{Stacked free parameter posterior distributions of the 5000-member mock galaxy cluster batch fitted with \texttt{GRAGAS}. All radial values are expressed in Mpc. The green lines indicate the true values of the mock galaxy cluster parameters. Blue dashed lines represent the 16th, 50th, and 84th percentile of each parameter distribution, and in the 2D histograms the 0.5, 1, 1.5, and 2 $\sigma$ equivalent contours are drawn.}
    \label{fig.gragasfit}
\end{figure*}

In Figure \ref{fig.gragasfit} we show the cumulative results of \texttt{GRAGAS} fits for the 5000-members (high mass) mock galaxy cluster batch, obtained by stacking all the free parameter posterior distributions from the same batch. The code is able to converge and exactly recover the values of the virial radius $R_\mathrm{200c}$ and the scale radius $r_\mathrm{s}$ of the total mass profile. The value of the number density profile scale radius, $r_\nu$, is also recovered by the code (see Fig. \ref{fig.gragasfit}, \ref{fig.tightposterior}), although not showing a clear convergence. In our runs of \texttt{GRAGAS}, we left $r_\nu$ as a free parameter to test the code at its most complete version, but it is a common practice in dynamical analyses to fit  its value externally (e.g. \citealt{Biviano_2025_CLASHanisotropisingle, Maraboli_2026_CLASHanisotropy}), especially when it is necessary to account for spectroscopic incompleteness. The small initial uniform prior (see the $\mathcal{L}_\mathrm{tot}$ entry in Table \ref{tab.priors}) does not allow \texttt{GRAGAS} to converge on the true $r_\nu$ value as well as it does with $R_\mathrm{200c}$ and $r_\mathrm{s}$, nevertheless this parameter is the least relevant to the extent of this analysis. The two anisotropy parameters, $\beta_0$ and $\beta_\infty$, are also weakly converging, but the code is able to reconstruct the correct total mass profile through $R_\mathrm{200c}$ and $r_\mathrm{s}$ anyway.

\begin{figure}
    \centering
    \includegraphics[width=\linewidth]{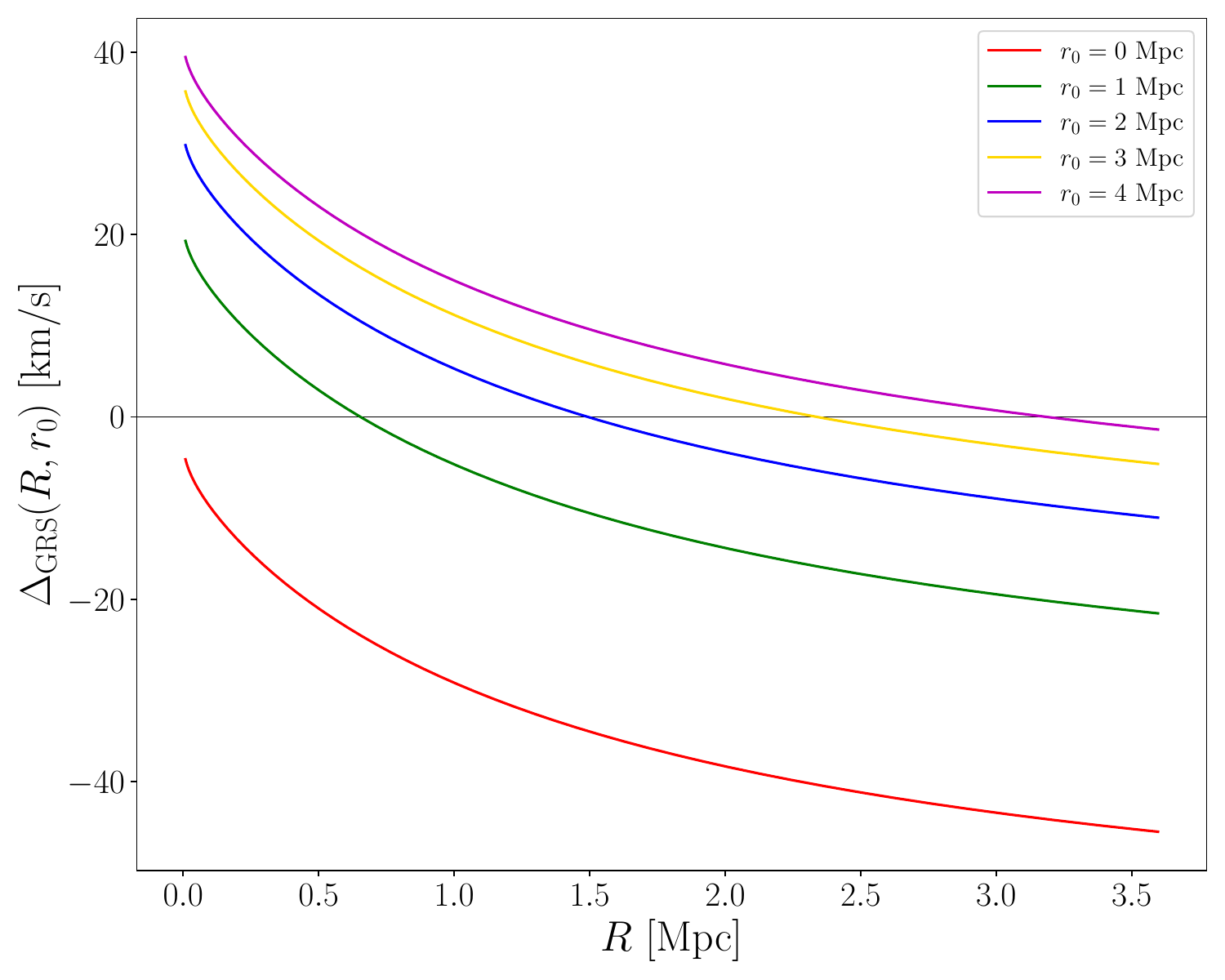}
    \caption{Theoretical projected GRS profiles for different values of $r_0$, computed through Eq. \ref{eq.projgrs}. The other parameters are kept fixed at $r_\mathrm{s}=1.57$ Mpc and $R_\mathrm{200c}=2.57$ Mpc.}
    \label{fig.teorgrs}
\end{figure}

The GRS-related parameter, $r_0$, shows a mild convergence towards small (typically $<1$) values, but its role in the whole analysis reveals to be marginal upon a closer look. The weakness of the GRS signal compared to a galaxy cluster LOS velocity dispersion is responsible for this mild convergence. In Figure \ref{fig.teorgrs}, we plot the theoretical $\Delta_\mathrm{GRS}(R,r_0)$ profiles for our baseline mock galaxy cluster varying the values of $r_0$. From this figure, we can argue that even if the value of $r_0$ changes much compared to the galaxy cluster spatial scale (0-4 Mpc), the corresponding mean projected velocity shift due to GRS varies far less than the velocity scale spanned by the cluster members: $\Delta_\mathrm{GRS}(R,4 \ \mathrm{Mpc})-\Delta_\mathrm{GRS}(R,0 \ \mathrm{Mpc})\approx40$ $\mathrm{km \, s} ^{-1}$. However, even if the exact value of $r_0$ is less relevant to the extent of a dynamical analysis with respect to the other parameter values, including GRS-induced PPS distortion in the dynamical model is the most important thing, as we discussed in section \ref{subsec.massbias}. The reported constraints of parameters with an almost flat posterior distribution could be linked to the priors. However, our choice of priors encloses a broad range of values, such that the given constraints are not artificially tightened.

\subsection{Maximum Likelihood and BIC comparisons} \label{subsec.biccomp}

\begin{figure}
    \begin{subfigure}
    \centering 
    \includegraphics[width=\linewidth]{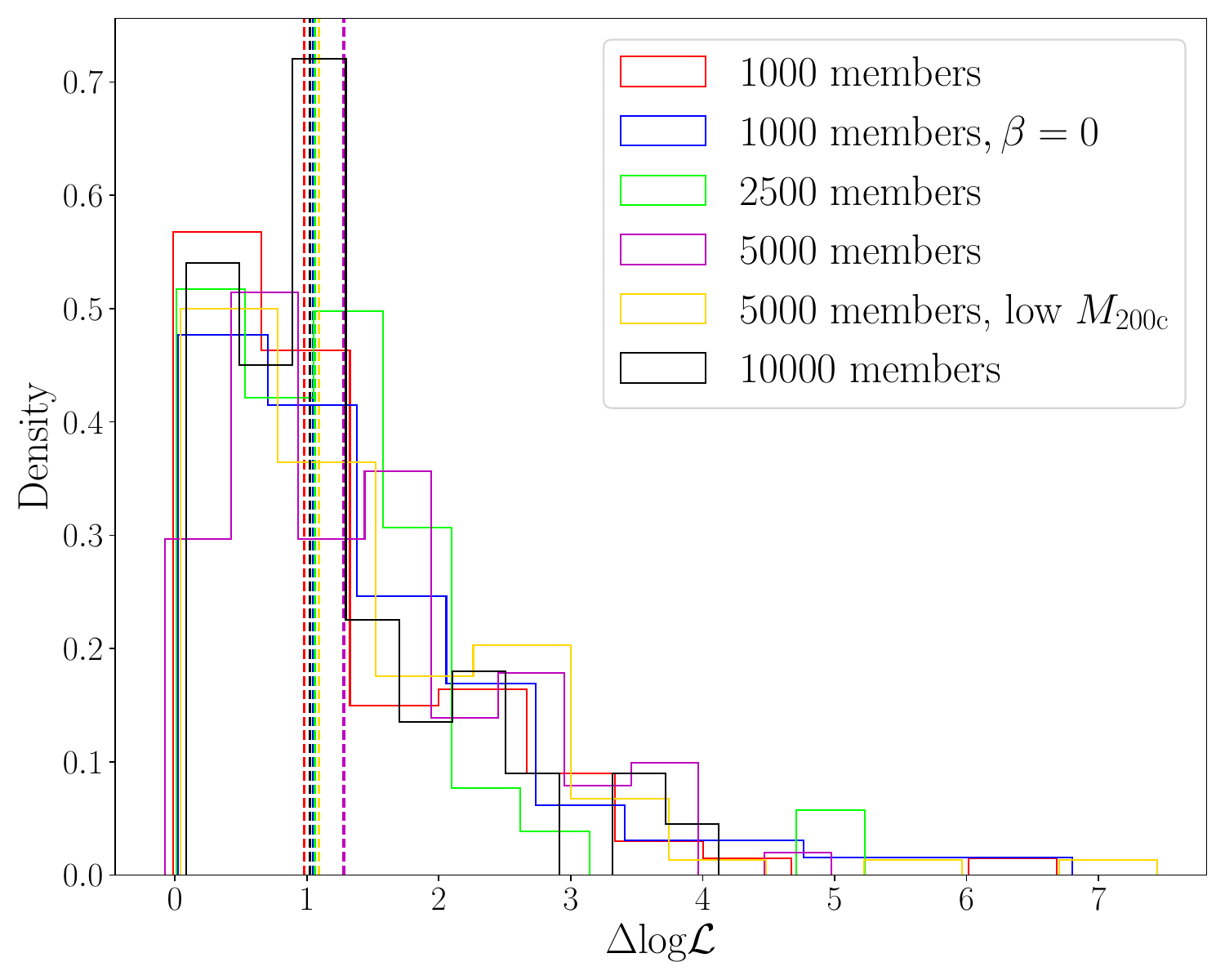}
    \end{subfigure} \\
    \begin{subfigure}
    \centering 
    \includegraphics[width=\linewidth]{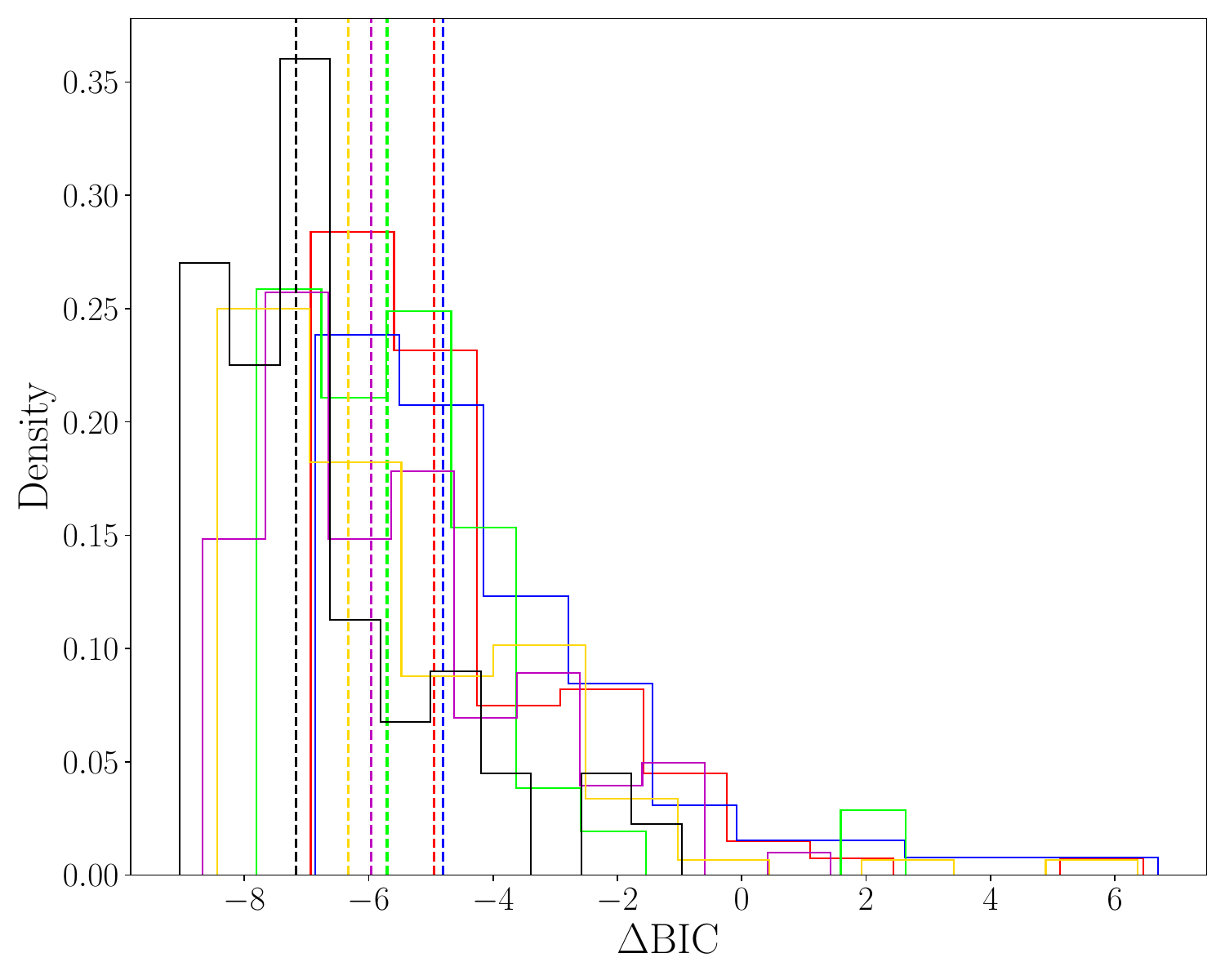}
    \end{subfigure} \\
    \begin{subfigure}
    \centering 
    \includegraphics[width=\linewidth]{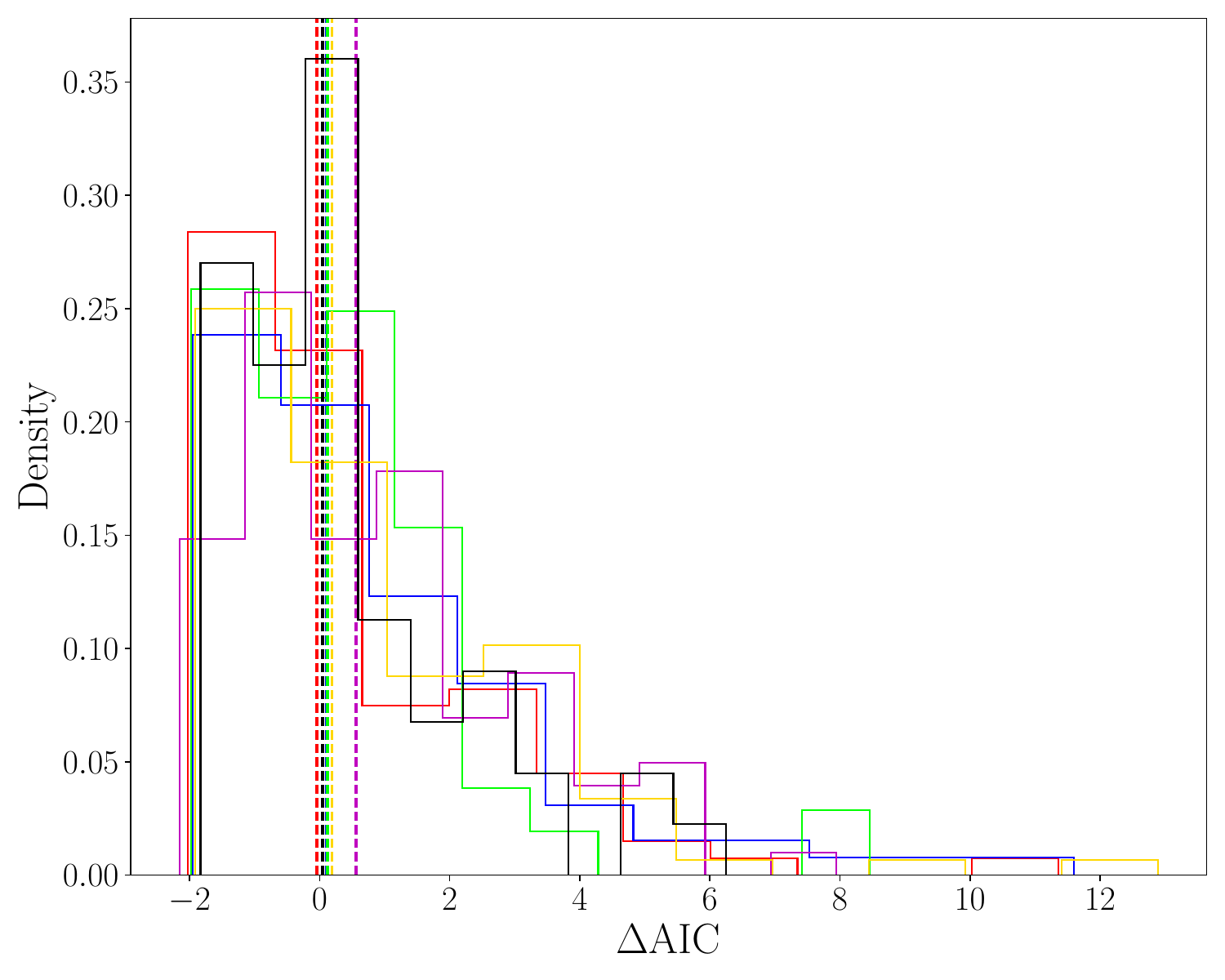}
    \end{subfigure} \\
    \caption{Upper panel: $\Delta \ln \mathcal{L}$ value distribution for each batch of mock galaxy clusters. Middle panel: corresponding $\Delta \mathrm{BIC}$ value distribution. Lower panel: corresponding $\Delta \mathrm{AIC}$ value distribution. 
     In all panels, the vertical dashed lines represent the 50th percentile of the corresponding distribution.}
    \label{fig.biccomparison}
\end{figure}

The second validation test for \texttt{GRAGAS} consists in a two-steps check on the statistical robustness of the dynamical analysis. In the upper panel of Figure \ref{fig.biccomparison}, we show the results for the likelihood difference
\begin{equation} \label{eq.deltalik}
    \Delta \ln \mathcal{L}=\ln \mathcal{L}_\mathrm{tot}(r_\mathrm{0, best},\vec{\theta}_\mathrm{best})- \ln \mathcal{L}_\mathrm{tot}'(\vec{\theta}_\mathrm{true}), 
\end{equation}
where we observe that in every tested batch from Table \ref{tab.clustergen}, $\Delta \ln \mathcal{L}$ is always strictly positive. Hence, \texttt{GRAGAS} always managed to find a best-fitting solution that maximises the likelihood $\mathcal{L_\mathrm{tot}}$ more than the true galaxy cluster parameter values do with $\mathcal{L}'_\mathrm{tot}(\vec{\theta}_\mathrm{true})=\mathcal{L_\mathrm{tot}}(\vec{\theta}_\mathrm{true}, \Delta_\mathrm{GRS}=0)$.

We also compute the BIC/AIC difference as
\begin{equation} \label{eq.deltabic}
    \Delta \mathrm{BIC}=2\Delta \ln \mathcal{L}-\ln N_\mathrm{mem} \quad ; \quad \Delta \mathrm{AIC}=2\Delta \ln \mathcal{L}-2,
\end{equation}
where $k=6$ for $\mathcal{L}_\mathrm{tot}$ in Eq. \ref{eq.gragaslik} and $k=5$ for the corresponding $\mathcal{L}_\mathrm{tot}'$. The middle panel of Figure \ref{fig.biccomparison} reports the BIC differences for each tested batch. According to \cite{Kass_1995_BICsignificance}, $\Delta \mathrm{BIC}>5$ values indicate that the GRS model is favoured with respect to the non-GRS companion model $\mathcal{L}_\mathrm{tot}'(\vec{\theta}_\mathrm{true})$ and, viceversa, $\Delta \mathrm{BIC}<-5$ values point when GRS model is disfavoured. Our classes of mock galaxy clusters, despite having all $\Delta \ln \mathcal{L}>0$, contain too few cluster members to allow for a robust GRS detection according to the $\Delta \mathrm{BIC}$ criterion. The trade-off between an additional free parameter (i.e. $r_0$) and a simpler model generally favours the latter option, since the GRS-induced distortion is not sufficiently sampled by the available cluster members. Nevertheless, this result for $\Delta \mathrm{BIC}$ does not interfere with the quality of the \texttt{GRAGAS} dynamical analysis, but only with its ability to detect a GRS signal out of stochastic noise.

The lower panel of Figure \ref{fig.biccomparison} shows instead the results for the AIC differences. In this case, $\Delta\mathrm{AIC}$ displays a more balanced evaluation of \texttt{GRAGAS} performances, as roughly half of each batch maximum $\mathcal{L_\mathrm{tot}}$ solutions has an AIC higher than its $\mathcal{L}'_\mathrm{tot}$ counterpart. Despite the fact that the $\Delta \mathrm{BIC}$ test does not find the GRS signal to be strong enough to clearly identify it, the positive $\Delta \mathrm{AIC}$ results show that GRS played a non-negligible role in our PPS analysis. This fact is also reflected in the results of the tests we perform on the $M_\mathrm{200c}$ overestimate bias in section \ref{subsec.biastests}, where we effectively notice different results based on the adopted model.

\begin{figure}
    \centering
    \includegraphics[width=\linewidth]{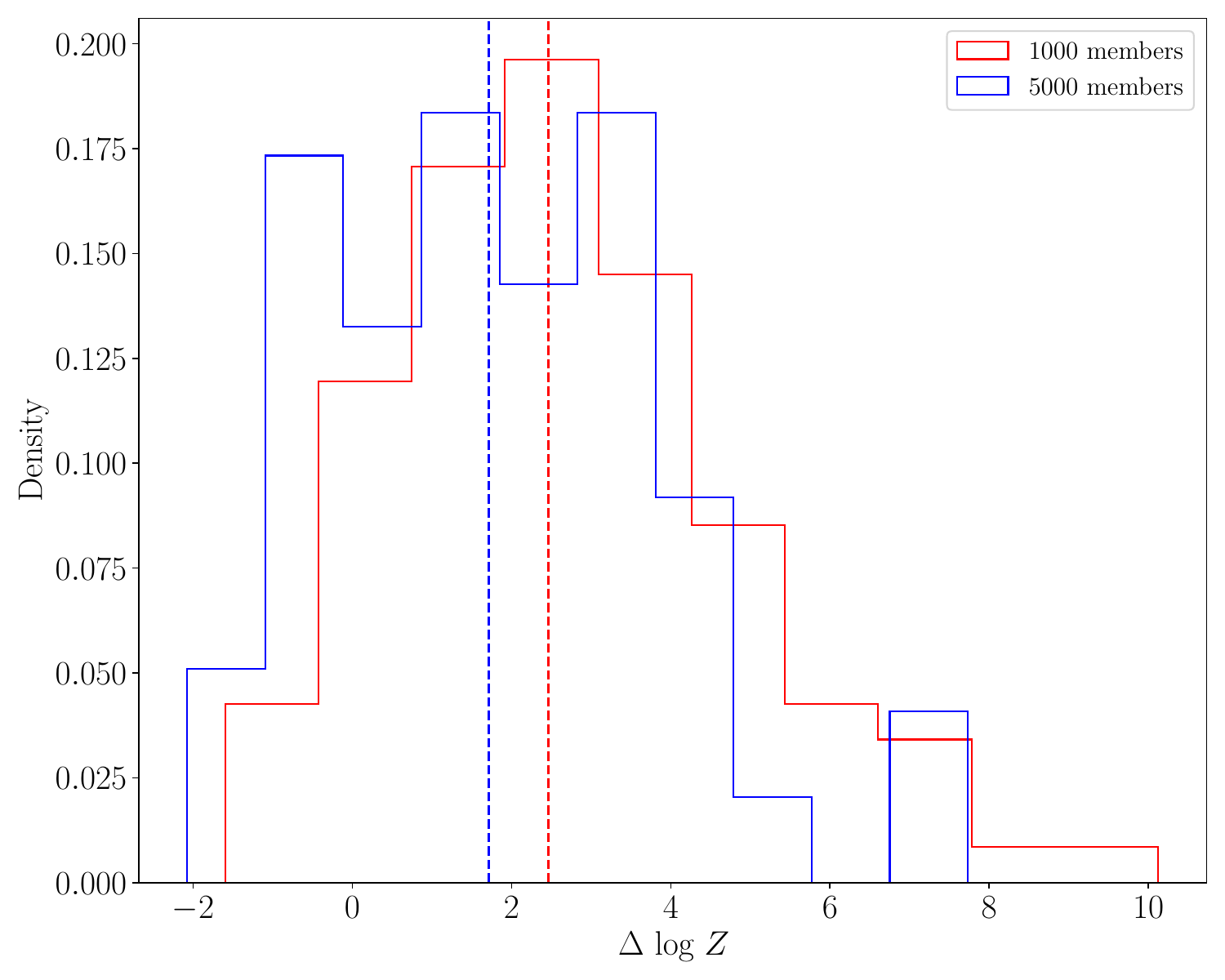}
    \caption{$\Delta \ln Z$ value distribution for the 1000 and 5000 members baseline batches. The vertical dashed lines represent the 50th percentile of the corresponding distribution.}
    \label{fig:placeholder}
\end{figure}

Finally, to further test the \texttt{GRAGAS} performances, we compute the evidence ratio between the the Laplace estimator of the evidence, $Z$:
\begin{equation}
    \ln Z (\mathcal{L})= \ln \mathcal{L}(\vec{\theta})+ \ln p(\vec{\theta}) + \frac{1}{2}\ln[|\mathrm{det}H(\mathcal{L},\vec{\theta})|]+\frac{k}{2}\ln(2\pi),
\end{equation}
where $\mathcal{L}(\vec{\theta})$ is the model likelihood, $\ln p(\vec{\theta})$ is the prior distribution of the free parameters $\vec{\theta}$, $H$ is the Hessian matrix of the likelihood computed at $\vec{\theta}$, and $k$ is the number of free parameters of the model. The likelihood-BIC-AIC comparisons between $\mathcal{L}_\mathrm{tot}(r_\mathrm{0, best},\vec{\theta}_\mathrm{best})$ and $\mathcal{L}_\mathrm{tot}'(\vec{\theta}_\mathrm{true})$ that we show above are obtained from a $\mathcal{L}_\mathrm{tot}$ fit and an evaluation of $\mathcal{L}_\mathrm{tot}'$ at the true parameter values. We consider the latter evaluation as the result of a $\mathcal{L}_\mathrm{tot}'$ fit with the same priors of $\mathcal{L}_\mathrm{tot}$ on the common parameters, therefore we compute the evidence ratio $\Delta \ln Z$ as
\begin{multline}
    \Delta \ln Z = \ln Z (\mathcal{L}_\mathrm{tot})\vert_{\vec{\theta}=(r_\mathrm{0, best},\vec{\theta}_\mathrm{best})}- \ln Z (\mathcal{L}_\mathrm{tot}')\vert_{\vec{\theta}=\vec{\theta}_\mathrm{true}}= \\
    =\Delta \ln \mathcal{L}+\Delta \ln p+\frac{1}{2}\Delta\ln[|\mathrm{det}H|] + \frac{1}{2}\ln(2\pi),
\end{multline}
where $\Delta\ln[|\mathrm{det}H|]=\ln[|\mathrm{det}H(\mathcal{L_\mathrm{tot}, \vec{\theta}_\mathrm{best}})|]-\ln[|\mathrm{det}H(\mathcal{L_\mathrm{tot}', \vec{\theta}_\mathrm{true}})|]$ and $\Delta \ln p$ is the difference between the $\ln p(\vec{\theta})$ corresponding to the two likelihoods. Due to the long computational time required to evaluate the determinant of $H$ for both $\mathcal{L}_\mathrm{tot}$ and $\mathcal{L}_\mathrm{tot}'$, we computed $\Delta \ln Z$ for the 1000 and 5000 members batches, and we report the results in Fig. \ref{fig:placeholder}. According to \cite{Kass_1995_BICsignificance}, similarly to the $\Delta$BIC value ranges, also these $ \Delta \ln Z$ values do not offer a conclusive answer about the GRS detection with our method, nevertheless they suggest that including GRS in the dynamical model has a detectable impact. Although the non-Gaussianity of some parameter posterior distributions may limit their applicability, the three reported criteria show results that are in agreement with each other.

\subsection{Companion likelihood fit comparison} \label{subsec.companionanalysis}

For this third validation step, we expected \texttt{GRAGAS} to find different local maxima of $\mathcal{L'_\mathrm{tot}}$ due to the absence of GRS in its definition. The analysis of our mock galaxy cluster batches with this likelihood brought slightly different results according to the prior distribution of the free parameters. 

When using large priors for each parameter, as we show in Figure \ref{fig.largeposterior}, the posterior distribution gradient is mainly driven by those paremeters \texttt{GRAGAS} is best at constraining, i.e. $r_\mathrm{s}$ and $R_\mathrm{200c}$. 
Considering also the general \texttt{GRAGAS} performances described in section \ref{subsec.gragasdynanalysis}, we deduce that the weak convergence of $r_\nu$, $\beta_0$ and $\beta_\infty$ is exploited by the code to compensate possible misinterpretations of PPS features, producing the bias presented in section \ref{subsec.massbias}. We refer to section \ref{subsec.biastests} for an in-depth discussion about the effects of this bias on the posterior distribution of a typical dynamical analysis that does not account for GRS.

When switching to tight priors (see Table \ref{tab.priors}), we chose to restrict only those of the weakly converging parameters. The first reason of this choice is to avoid local likelihood maxima for the least sensitive parameters, that would exploit their weak convergence just for compensation in favour of other parameters. The second is that employing tight priors  for all model parameters is almost equivalent to evaluate $\mathcal{L}_\mathrm{tot}'(\vec{\theta}_\mathrm{true})$, thus repeating our previous point. Hence, after tightening the priors for $r_\nu$, $\beta_0$, and $\beta_\infty$, the resulting posterior distribution for $r_\mathrm{s}$ and $R_\mathrm{200c}$ deviated from the true values towards slightly higher ones, as we show in the single-cluster example in Figure \ref{fig.tightposterior}. This behaviour reflects again the bias presented in section \ref{subsec.massbias}.

\section{Discussion} \label{sec.discussion}

The \texttt{GRAGAS} method for GRS detection and analysis embodies a new approach to both GRS inclusion in dynamical modelling and GRS measurements. The technique presented in section \ref{subsec.gragas} 
is based on some premises that we further discuss below.

\subsection{Input sample for \texttt{GRAGAS}}

The results achieved with \texttt{GRAGAS}, besides the structure of its likelihood, depend also on the galaxy cluster input sample. Traditional GRS studies \citep{Wojtak_2011_gravzSDSS,Jimeno_2015_gravz,Mpetha_2021_gravzSPIDERS,Rosselli_2023_gravz}, based on large galaxy cluster databases from sky surveys, typically select cluster members by identifying the BCG and including all galaxies within a pre-determined projected radius and a redshift range around the BCG. Although this selection process is highly efficient given the number of galaxy clusters to be analysed ($\approx 10^3$ - $10^4$), on the other hand it has very little control on some potentially relevant systematics. The high number of fiducial cluster members involved in the GRS analysis, combined with models that account for the presence of interlopers, are the key factors to mitigate the effects of the sample impurity. However, this kind of selection introduces at the same time a large source of uncertainty due to the poor cluster centre identification \citep{Tsaprazi_2026_gravzsystematics}.

In our case, the limited number of required cluster members allows for a careful selection of them, and the analysis of the PPS distortion with $z_\mathrm{ref}=\bar{z}$ automatically avoids the issue of determining the position of the cluster centre. A high purity of the \texttt{GRAGAS} input sample is at the same time fundamental to obtain reliable results from the PPS fit. First, a significant interloper component in the input sample would bring higher noise to the (already low) GRS signal. Then, adding one (or more) free parameters in the model to account for interlopers would have made the trade-off between additional parameters and simpler models, discussed in section \ref{subsec.biccomp}, far worse. Such increase of parameters would require many more cluster members to detect GRS with the \texttt{GRAGAS} method and to pass the corresponding $\Delta \mathrm{BIC}$ validation. 

Since the purpose of \texttt{GRAGAS} is to make GRS analysis available for small samples of clusters, we decided not to introduce an interloper parametrisation in the likelihood as many papers mentioned in section \ref{sec.intro} do. In fact, \texttt{GRAGAS} can work efficiently only on virialised clusters of high mass, observed with high spectroscopic quality and coverage, that allow interloper removal methods to work efficiently. As examples, at the first cluster member identification step the \texttt{CLUMPS} algorithm \citep[Appendix A of][]{Biviano_2021_GOGREEN&CLUMPS} in the recalibrated version by \cite{Maraboli_2026_CLASHanisotropy} allows to achieve a purity of $\geq 85$\% and a completeness of $\geq 99$\% for galaxies with a \texttt{CLUMPS} membership probability of $\geq 0.5$. In a further step, to refine the cluster membership, the \texttt{DS+} algorithm for substructure removal \citep{Benavides_2023_clustersubstructureDS+}
could further help in removing external infalling galaxy group members from the sample of virialised cluster members. These criteria would allow for a safe use of \texttt{GRAGAS}, avoiding the introduction of an additional free parameter and granting reliable results. Observational biases can compromise the effectiveness of the \texttt{GRAGAS} analysis, although their impact is very hard to quantify. For example, triaxiality is a general issue for any kind of dynamical analysis \citep[see sect. 3.5.3 in][and references therein]{BivianoPizzuti_2026_dynreview} and it can add a systematic error on the measured $\sigma_\mathrm{LOS}$ of $\sim10\%$ \citep{Wojtak_2013_triaxialityeffects}. Stacking multiple galaxy clusters can mitigate the triaxiality issues, since the different orientations of the stacked clusters averages out their elongations, thus restoring an ideal condition to employ \texttt{GRAGAS}. Completeness issues may also affect the GRS analysis, although they can be mitigated by an adequate spectroscopic coverage. Nevertheless, the effects of incompleteness may just be reconducted to a loss of available cluster members, thus increasing the noise over the GRS signal.

\subsection{Testing the $M_\mathrm{200c}$ overestimate bias}  \label{subsec.biastests}

\begin{figure}
\begin{subfigure}
\centering 
\includegraphics[width=\linewidth]{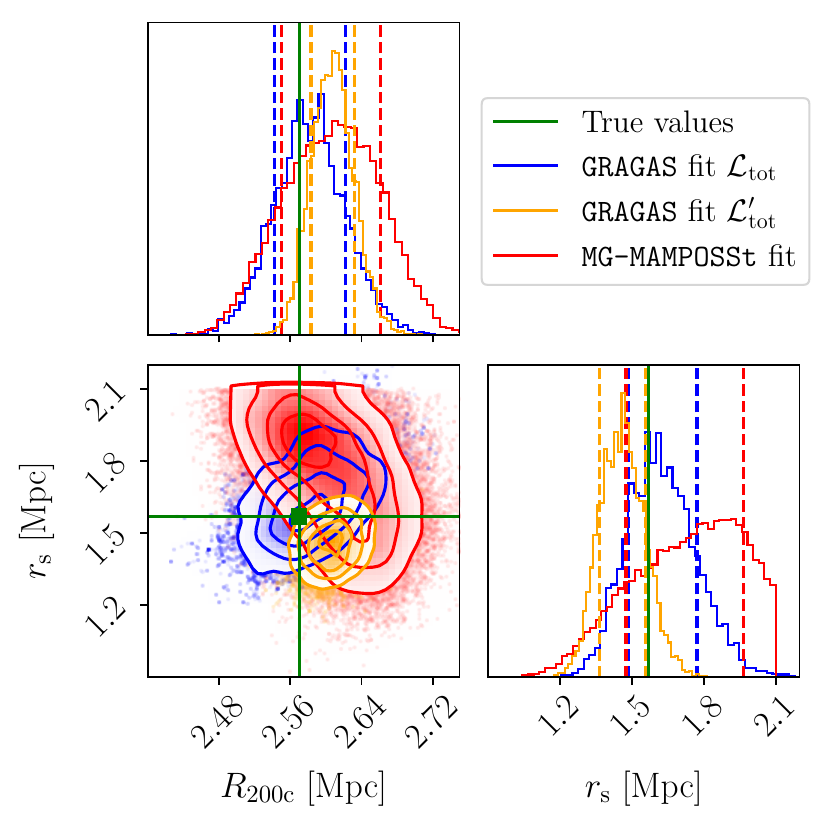}
\end{subfigure} \\
\begin{subfigure}
\centering 
\includegraphics[width=\linewidth]{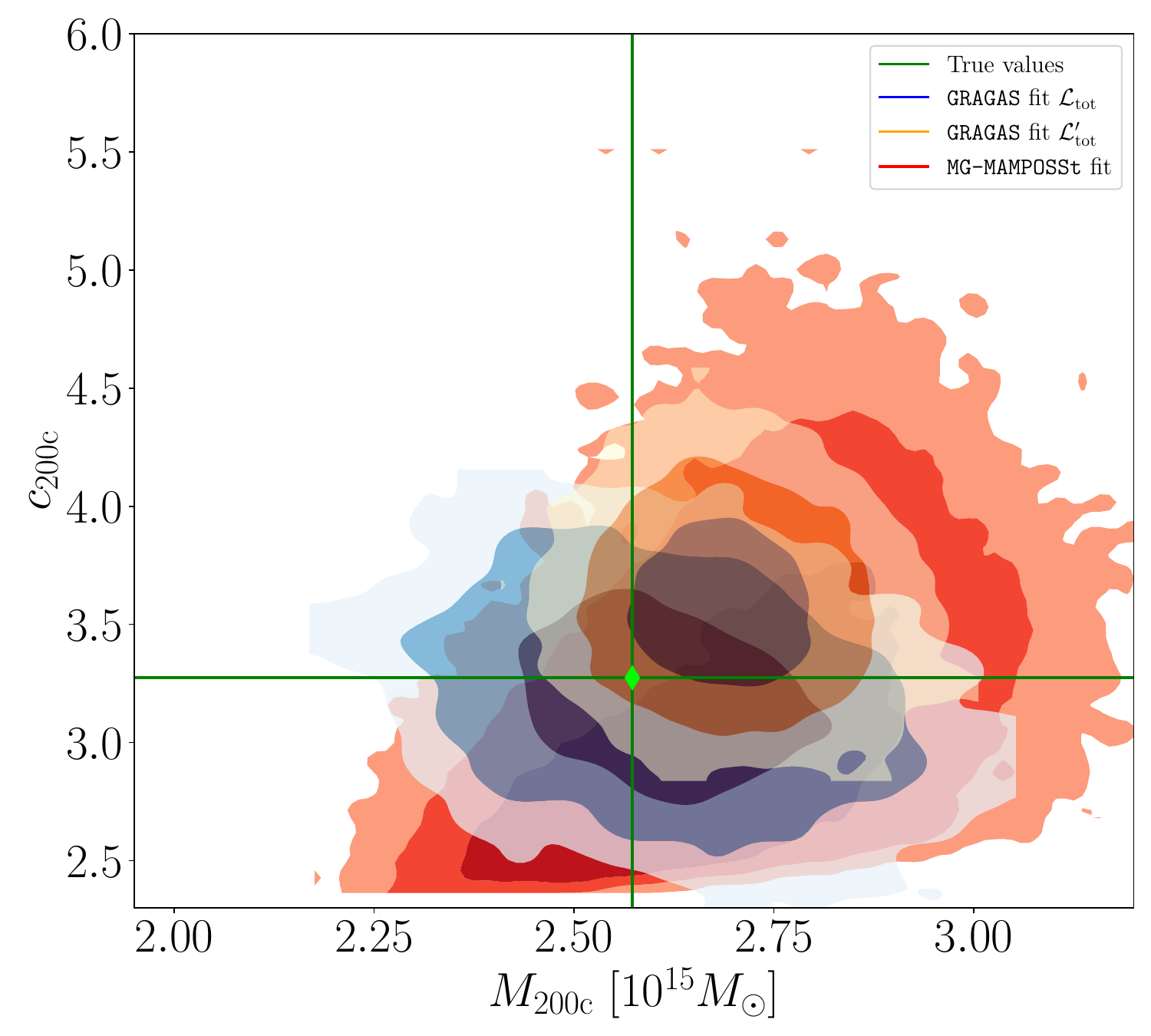}
\end{subfigure}
\caption{\texttt{MG-MAMPOSSt} and \texttt{GRAGAS} results on the tests for the virial mass overestimate bias on a mock galaxy cluster with 5000 members. Upper panel: comparison of the different $r_\mathrm{s}$ and $R_\mathrm{200c}$ posterior distribution from the \texttt{GRAGAS} fits with $\mathcal{L}_\mathrm{tot}$, $\mathcal{L}_\mathrm{tot}'$ and the \texttt{MG-MAMPOSSt} fit. The green lines indicate the true values of the mock galaxy cluster parameters, while dashed lines represent the 16th and 84th percentiles of each parameter distribution. In the 2D histograms the 0.5, 1, 1.5, and 2 $\sigma$ equivalent contours are drawn. Lower panel: the corresponding $M_\mathrm{200c}$- $c_\mathrm{200c}$ parameter distribution. Here the contours indicate the 68\%, 95\%, and 99\% confidence intervals, respectively. }
\label{fig.massbias}
\end{figure}

\begin{figure}
\begin{subfigure}
\centering 
\includegraphics[width=\linewidth]{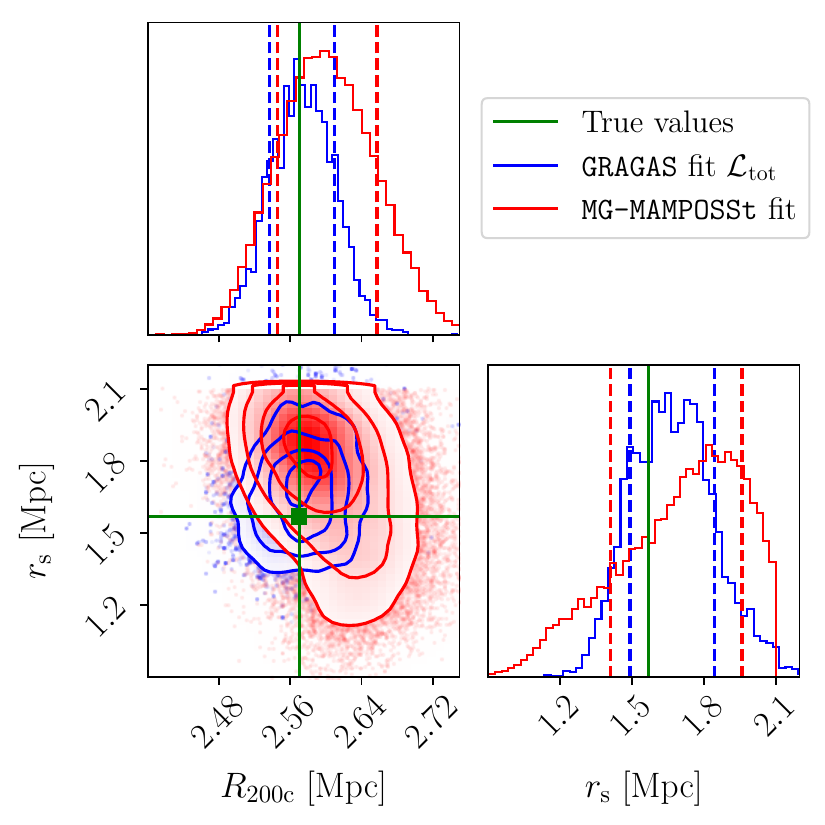}
\end{subfigure} \\
\begin{subfigure}
\centering 
\includegraphics[width=\linewidth]{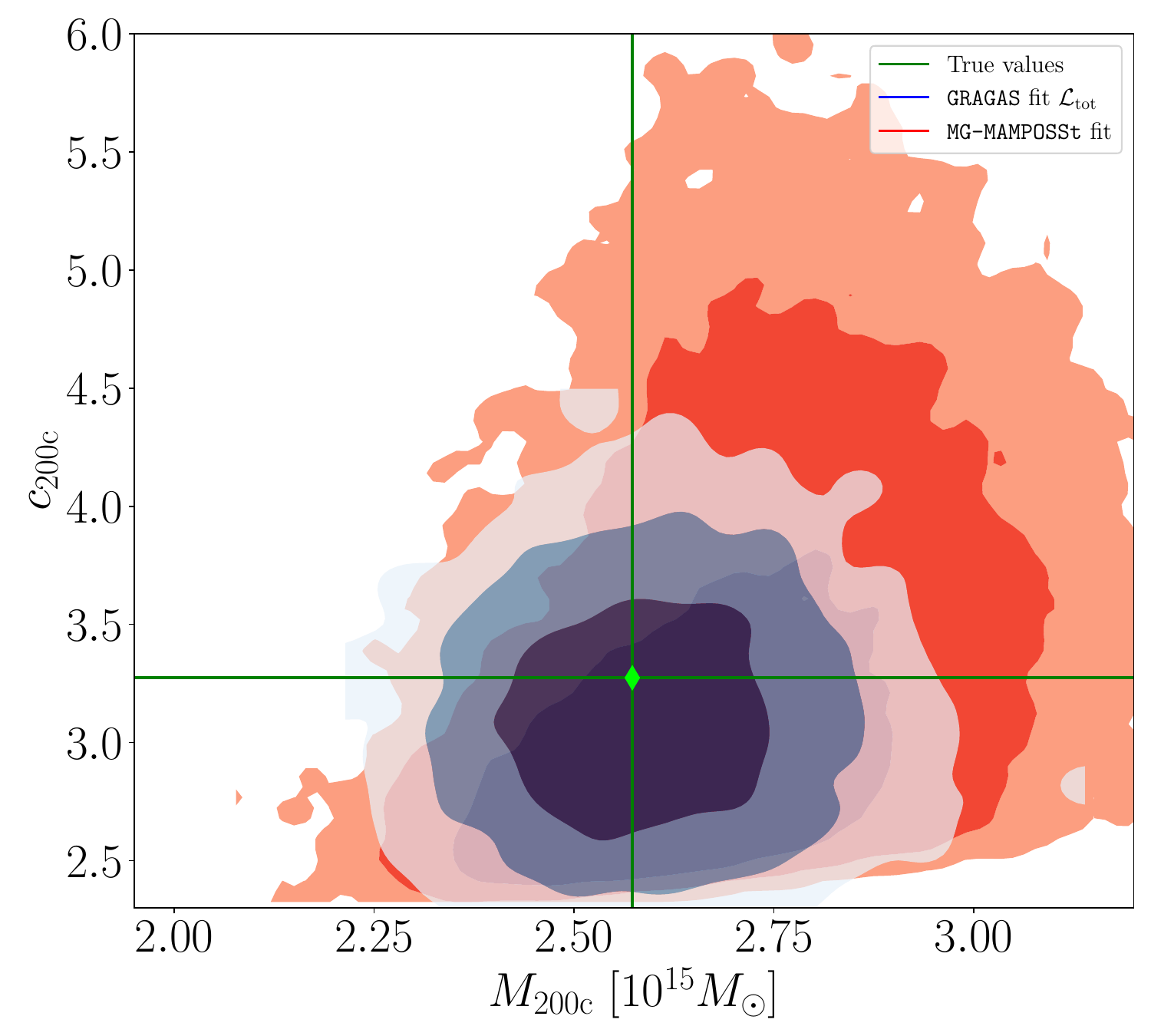}
\end{subfigure}
\caption{\texttt{MG-MAMPOSSt} and \texttt{GRAGAS} results on the tests for the virial mass overestimate bias on a mock galaxy cluster with 2500 members. See Figure \ref{fig.massbias} for further details.}
\label{fig.massbias_2500}
\end{figure}

\begin{figure}
\begin{subfigure}
\centering 
\includegraphics[width=\linewidth]{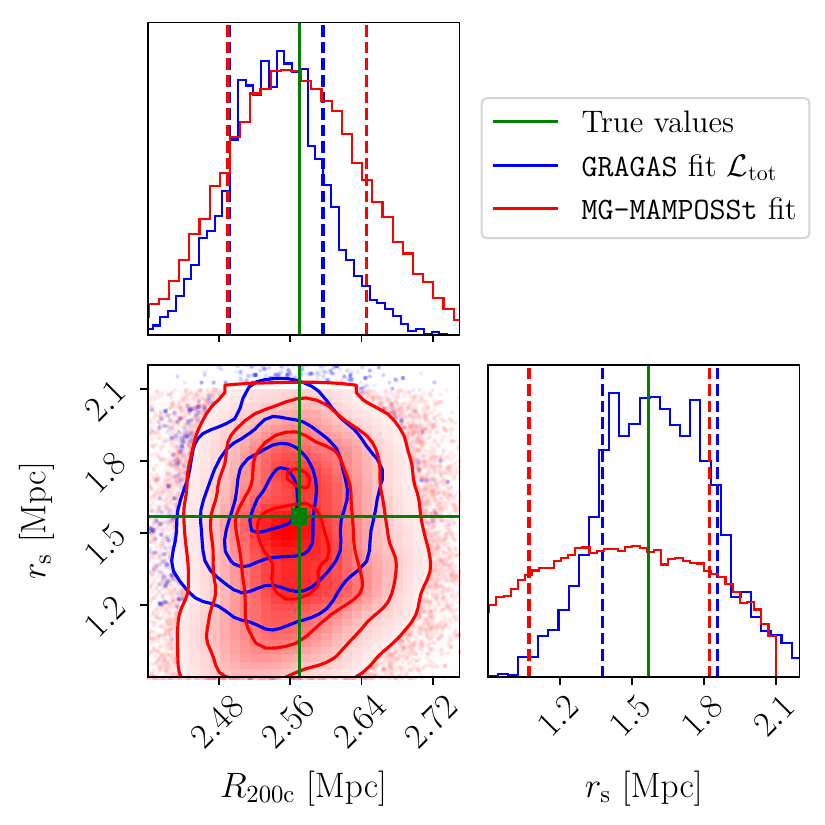}
\end{subfigure} \\
\begin{subfigure}
\centering 
\includegraphics[width=\linewidth]{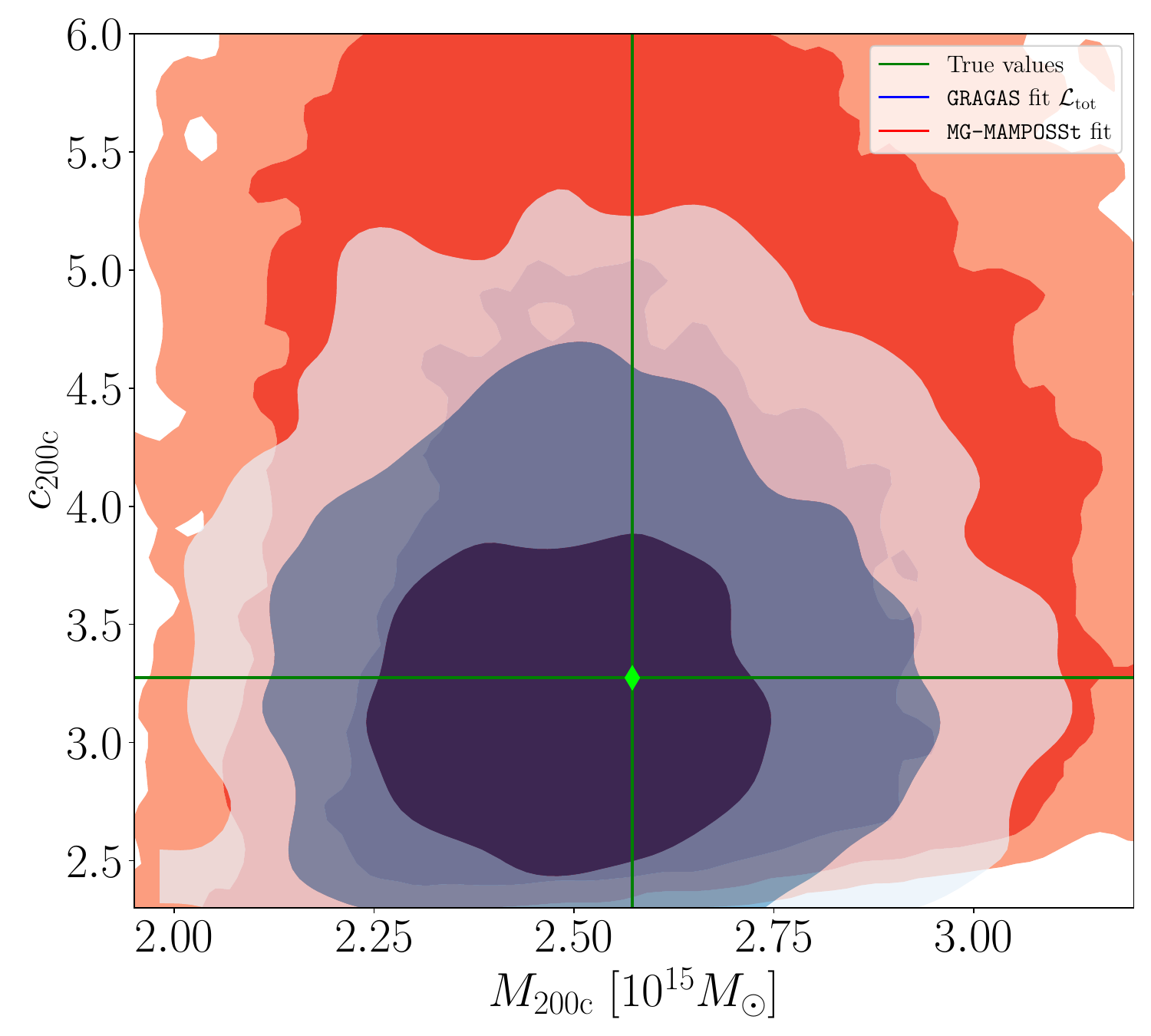}
\end{subfigure}
\caption{\texttt{MG-MAMPOSSt} and \texttt{GRAGAS} results on the tests for the virial mass overestimate bias on a mock galaxy cluster with 1000 members. See Figure \ref{fig.massbias} for further details.}
\label{fig.massbias_1000}
\end{figure}

We test the effects of the bias presented in section \ref{subsec.massbias} on the free parameter posterior distribution of a parametric dynamical model. The bias effect involves a raise of the measured $\sigma_\mathrm{LOS}$, which does not imply uniquely a bias in $R_\mathrm{200c}$ (and consequently $M_\mathrm{200c}$), but also a bias on anisotropy due to the degeneracy between these quantities. In addition to the \texttt{GRAGAS} analysis with $\mathcal{L}'_\mathrm{tot}$, we test the \texttt{MG-MAMPOSSt} \citep{Mamon_2013_MAMPOSSt, Pizzuti_2023_MGMAMPOSSt} response to this bias for a more independent investigation. In the upper panel of Figure \ref{fig.massbias} we show the posterior distribution of $r_\mathrm{s}$ and $R_\mathrm{200c}$ for different fitting methods. The \texttt{GRAGAS} posterior distributions come from a mock galaxy cluster from the 5000-member batch ($M_\mathrm{200c}=2.57\times10^{15}$ M$_\odot$), and the \texttt{MG-MAMPOSSt} one is obtained by fitting the same cluster with equivalent priors. We employed the same profiles that we listed in section \ref{subsec.gragas} to perform the \texttt{MG-MAMPOSSt} analysis. To assess the impact of this bias when fewer tracers are available, we performed the \texttt{GRAGAS}-\texttt{MG-MAMPOSSt} test on a mock galaxy cluster from the 2500-members batch (Figure \ref{fig.massbias_2500}) and on one from the anisotropic 1000-member batch (Figure \ref{fig.massbias_1000}). We further tested the robustness of our $R_\mathrm{200c}$ bias by measuring the difference $\Delta R_\mathrm{200c}$ between the \texttt{MG-MAMPOSSt} best-fit $R_\mathrm{200c}$ value and the \texttt{GRAGAS} best-fit $R_\mathrm{200c}$ on 10 random galaxy clusters extracted from the 5000-member batch ($M_\mathrm{200c}=2.57\times10^{15}$ M$_\odot$).

\subsubsection{Effect on viral mass measurements}
\label{sec:mvirexcess}
In the \texttt{GRAGAS} analysis, as we report in section \ref{subsec.companionanalysis}, we find that by using large priors on the free parameters, the misinterpretation of the GRS-induced distortion results in a shift of the preferred anisotropy values. On the other hand, when tight priors are applied to the anisotropy parameters (see Fig. \ref{fig.tightposterior}), the $R_\mathrm{200c}$ best-fitting values is higher than the true one. Considering this latter case, the difference between the best-fitting value $R_\mathrm{200c}^\mathrm{fit}=(2.61 \pm 0.02)$ Mpc and the true value $R_\mathrm{200c}^\mathrm{true}=2.57$ Mpc is $R_\mathrm{200c}^\mathrm{fit}-R_\mathrm{200c}^\mathrm{true}=(0.04\pm0.02)$ Mpc, outside the confidence interval. With these results, $(R_\mathrm{200c}^\mathrm{fit}-R_\mathrm{200c}^\mathrm{true})/R_\mathrm{200c}^\mathrm{true}\approx 1.7\%$, which translates in a $\approx 5\%$ higher $M_\mathrm{200c}$ value. This estimate of the virial mass bias, at least for massive galaxy clusters where the GRS-induced PPS distortion is greater, may be relevant for high-precision measurements. Considering that current uncertainties on $M_\mathrm{200c}$ usually exceed 10\% (see e.g. the paper by \citealt{Sartoris_2020_AS1063}, where they measure $M_\mathrm{200c}=(2.87\pm0.3)\times10^{15}M_\odot$ for the galaxy cluster AS1063, or else the expected confidence intervals reported by \citealt{Mamon_2013_MAMPOSSt} for a typical \texttt{MAMPOSSt} analysis), a $\sim 5 \%$ bias does not seem to be particularly relevant, nonetheless conceptually noteworthy.

The test with \texttt{MG-MAMPOSSt} further supports the evidence we find with \texttt{GRAGAS}. In this case, even with large priors on \texttt{MG-MAMPOSSt} for all free parameters, the best-fitting solution converges to the true values of the anisotropy parameters, but it does not for $r_\mathrm{s}$ and $R_\mathrm{200c}$. Their posterior distribution presents confidence intervals $\sim40\%$ larger than those from the standard \texttt{GRAGAS} analysis (blue lines in Fig. \ref{fig.massbias}), that barely include the true values. The best-fitting values of $R_\mathrm{200c}$ are in agreement with those we find in the tight prior $\mathcal{L}'_\mathrm{tot}$ analysis (orange lines in Fig. \ref{fig.massbias}) with \texttt{GRAGAS}. We remark that in this latter case, the confidence intervals on the $\mathcal{L}'_\mathrm{tot}$ \texttt{GRAGAS} analysis are significantly smaller than those of \texttt{MG-MAMPOSSt} just because of their tight priors.

In the cases with fewer cluster members, the confidence intervals of the \texttt{GRAGAS} analysis are broader with respect to the 5000-member scenario, but so it is for those of the \texttt{MG-MAMPOSSt} analysis. In the 2500-member case, the $R_\mathrm{200c}$ posterior distributions obtained with \texttt{GRAGAS} and \texttt{MG-MAMPOSSt} still show a slight displacement between each other, although they are almost blended. In the 1000-member case, instead, the two $R_\mathrm{200c}$ posterior distributions are overlapping, with broad confidence intervals. However, the GRS-including model by \texttt{GRAGAS} allows for a sampling of $r_\mathrm{s}$ and $R_\mathrm{200c}$ more accurate than the one by \texttt{MG-MAMPOSSt}, showing tighter confidence intervals for all the three cases. This behaviour, as we discuss in the next section, has a strong impact on the accuracy of galaxy cluster concentration and virial mass measurements. The robustness of this result is further exemplified by the mean value of $\Delta R_\mathrm{200c}$, which is $\langle\Delta R_\mathrm{200c}\rangle=(0.015 \pm 0.004)$ Mpc.

\subsubsection{Effect on concentration measurements} \label{subsec.massconc}

In the lower panel of Figures \ref{fig.massbias}, \ref{fig.massbias_2500}, \ref{fig.massbias_1000}, we analyse the impact of this bias on the concentration parameter, $c_\mathrm{200c}=R_\mathrm{200c}/r_{-2}$, and on the virial mass $M_\mathrm{200c}$. The $c_\mathrm{200c}$ distribution is obtained by dividing the sampled $R_\mathrm{200c}$ value with the corresponding $r_{-2}$ from the same set of sampled parameters for each step of the Markov chain.

We observe different behaviours of the tested algorithms for the 5000-member test shown in Fig. \ref{fig.massbias}: \texttt{GRAGAS} with $\mathcal{L}_\mathrm{tot}'$ tends to overestimate the concentration value, while \texttt{MG-MAMPOSSt} generally does the opposite. The $1\sigma$ (68\%) confidence regions of both algorithms are larger than those of $R_\mathrm{200c}$, and they do not always include the true values of $M_\mathrm{200c}$ and $c_\mathrm{200c}$ simultaneously. With fewer cluster members, the confidence regions are broadened, making both the $c_\mathrm{200c}$ and the $M_\mathrm{200c}$ posterior distributions overlap.

However, in all three cases we can see that \texttt{GRAGAS} performs better than \texttt{MG-MAMPOSSt} in the $M_\mathrm{200c}$- $c_\mathrm{200c}$ parameter space. Therefore, we conclude that the inclusion of GRS in dynamical modelling of galaxy clusters is effectively worth for accurate measurement of quantities for galaxy cluster cosmology, such as $M_\mathrm{200c}$ and $c_\mathrm{200c}$, and the calibration of mass-dependent scaling relations.

\subsection{Assumptions on \texttt{GRAGAS} likelihood} \label{subsec.likassumption}

To address the potential kurtosis issue, presented in section \ref{subsec.gragas}, of the $\mathcal{L}_\mathrm{tot}$ Gaussian parametrisation (Eq. \ref{eq.gragaslik}), we generated a batch of 1000-member galaxy clusters with $\beta_0=\beta_\infty=0$. For these clusters, the kurtosis of the $v_\mathrm{LOS}$ distribution is the same as that of a Gaussian, thus perfectly matching the $\mathcal{L}_\mathrm{tot}$ assumption.

The results of the \texttt{GRAGAS} analysis on this sample, shown in Figure \ref{fig.isoposterior}, are totally compatible with the other batches of this work. The posterior distribution of the free parameters has the same characteristics of those described in section \ref{subsec.gragasdynanalysis} and exemplified in Figure \ref{fig.gragasfit}. In addition, in Figure \ref{fig.biccomparison} we show that the $\Delta \mathrm{BIC}$ distribution of this isotropic batch follows the same pattern of the anisotropic 1000-member $\Delta \mathrm{BIC}$ distribution. Hence, we conclude that the Gaussian assumption adopted in Eq. \ref{eq.gragaslik} is properly justified for our analysis.

\section{Summary and conclusions} \label{sec.conclusion}

In this work, we presented a new method for the analysis of the gravitational redshift signal effect in massive galaxy clusters. Our analysis of the overall GRS-induced PPS distortion abandons the traditional binned average approach, opting for a more controlled starting dataset and reducing systematic effects, such as the cluster centre choice. Moreover, we discovered a bias affecting dynamical analyses that do not include GRS and that in most cases leads to an overestimate of $M_\mathrm{200c}$. In the following, we summarise our method and our key results:
\begin{itemize}
    \item To allow for GRS analysis also in samples of $10^3$ - $10^4$ cluster members, we designed a method that performs an indirect detection of GRS signal. The key strategy (section \ref{sec.methods}) is to compare the likelihood of two "companion" dynamical models, one including GRS and one not.
    \item We developed a code, \texttt{GRAGAS} (section \ref{subsec.gragas}), that is capable of analysing the overall PPS distortion induced by GRS (Eq. \ref{eq.gragaslik}). It adopts parametric profiles for $\nu (r)$, $M(r)$, and $\beta (r)$, presented in Eqs. \ref{eq.NFW}, \ref{eq.hernmass}, \ref{eq.betagt}. To validate \texttt{GRAGAS} performances, we set three criteria (section \ref{subsec.validation}) about a) reconstructing the correct galaxy cluster parameters from the PPS fitting; b) assessing that the best-fitting GRS model, with likelihood $\mathcal{L}_\mathrm{tot}(\vec{\theta}_\mathrm{best}, \Delta_\mathrm{GRS}\neq0)$, is better than the companion one computed with the true cluster parameters, with likelihood $\mathcal{L_\mathrm{tot}}'(\vec{\theta}_\mathrm{true})=\mathcal{L_\mathrm{tot}}(\vec{\theta}_\mathrm{true}, \Delta_\mathrm{GRS}=0)$, through likelihood comparison ($\Delta \ln \mathcal{L}$, $\Delta \mathrm{BIC}$, and $\Delta \mathrm{AIC}$, respectively in Eqs. \ref{eq.deltalik} and \ref{eq.deltabic}); c) checking the behaviour of the companion likelihood around local maxima.
    \item We built different sets of mock galaxy clusters to test the \texttt{GRAGAS} validation points (section \ref{sec.clustergenerator}, Table \ref{tab.clustergen}). Our mocks assume spherical symmetry, virialisation, absence of streaming motions, and a 3D Gaussian distribution of velocities (Eqs.\ref{eq.velfunc} and \ref{eq.sigmar}). The main characteristic we varied in the different set of mocks was the number of cluster members, from 1000 to $10\,000$.
    \item We found that with \texttt{GRAGAS} we can always obtain the true parameters of the mock galaxy clusters (section \ref{subsec.gragasdynanalysis}, Figure \ref{fig.gragasfit}). The positive $\Delta \mathrm{AIC}$ test results showed that GRS played a non-negligible role in our PPS analysis, although according to the $\Delta \mathrm{BIC}$ test its signal is not high enough to be robustly separated from the noise (section \ref{subsec.biccomp}, Figure \ref{fig.biccomparison}). Furthermore, the effectiveness of our GRS analysis is also highlighted by the results about the virial mass overestimate. 
    \item When analysing a PPS without accounting for GRS, the unaccounted distortion generates a positive bias in the observed LOS velocity dispersion (section \ref{subsec.massbias}). This bias can influence both the measured velocity anisotropy profile and the measured virial mass value, depending on the adopted sampling algorithm. We tested this bias by performing a \texttt{GRAGAS} fit with $\mathcal{L}_\mathrm{tot}'$ and a \texttt{MG-MAMPOSSt} fit (Figure \ref{fig.massbias}). When anisotropy is correctly recovered, we find that such bias is responsible for a $\approx 5\%$ overestimate of $M_\mathrm{200c}$ values.
\end{itemize}

The advantages in constraining the $M_\mathrm{200c}$- $c_\mathrm{200c}$ parameter space through GRS-including dynamical models directly impact the existing concentration-mass relations \citep[e.g.][]{Merten_2015_WLmasses}. These results show that it is worth including the GRS effect in dynamical models of galaxy clusters, even if this does not imply a clear detection ($\Delta \mathrm{BIC}>0$, see Fig. \ref{fig.biccomparison}) of its signal in such small samples. 

In this work, we demonstrated the effectiveness of GRS modelling in virialised galaxy clusters. Even with few ($\sim1000$) cluster members available, GRS resulted in a key feature to improve by $\sim30\%$ the constraints of galaxy cluster virial quantities (section~\ref{sec:mvirexcess}), especially those which are employed to calibrate cosmological scaling relations (section \ref{subsec.massconc}; Figures \ref{fig.massbias}, \ref{fig.massbias_2500}, \ref{fig.massbias_1000}). Small stacks of rich galaxy clusters (with $\gtrsim 5000$ cluster members) can further reduce by $\sim30\%$ the confidence intervals of the measurements made with $\sim1000$ members.
On the other hand, large galaxy cluster surveys will allow GRS studies to probe different gravity theories on a very wide range of virial masses and cluster redshifts. The primary benefit of this survey-approach is the extremely high number of available cluster members, that makes direct GRS detection possible. However, large surveys often provide low spectroscopic completeness (e.g. due to target selection or fibre collision) and poor cluster centre identification, and these can be challenging sources of systematic errors when looking for deviations from GR. Moreover, the typical standardised cluster member selection algorithm, which is of practical use for the high number of targeted clusters, makes the final cluster member sample more subject to interloper contamination.

Our approach, instead, is focused on a high control of the galaxy cluster sample, involving spectroscopic completeness, accurate member selection, refined knowledge of the cluster centre and of the member spatial distribution. Such control on many sides of the galaxy cluster analysis is the crucial point for high-precision dynamical measurements, that can account for weak signals like that of the GRS. 

Future studies on galaxy clusters could highly benefit from the combination of the GRS analysis and a few, but well-studied, massive objects. Future Stage-V spectroscopic facilities, such as the \texttt{Wide-field Spectroscopic Telescope} \citep[WST; ][]{Mainieri_2024_WST}, will greatly enhance the availability of spectroscopic data, making GRS-including analyses more and more compelling.

\bibliography{biblio_def}

@STRING{mnras = {MNRAS}}

@STRING{aap = {A\&A}}

@STRING{apj = {ApJ}}

@ARTICLE{Pizzuti_2019,
       author = {{Pizzuti}, Lorenzo and {Saltas}, Ippocratis D. and {Casas}, Santiago and {Amendola}, Luca and {Biviano}, Andrea},
        title = "{Future constraints on the gravitational slip with the mass profiles of galaxy clusters}",
      journal = {\mnras},
         year = 2019,
        month = jun,
       volume = {486},
       number = {1},
        pages = {596-607},
          doi = {10.1093/mnras/stz825},
archivePrefix = {arXiv},
       eprint = {1901.01961},
 primaryClass = {astro-ph.CO},
       adsurl = {https://ui.adsabs.harvard.edu/abs/2019MNRAS.486..596P}
}

@ARTICLE{Vasiliev2019,
       author = {{Vasiliev}, Eugene},
        title = "{AGAMA: action-based galaxy modelling architecture}",
      journal = {\mnras},
         year = 2019,
        month = jan,
       volume = {482},
       number = {2},
        pages = {1525-1544},
          doi = {10.1093/mnras/sty2672},
archivePrefix = {arXiv},
       eprint = {1802.08239},
 primaryClass = {astro-ph.GA},
       adsurl = {https://ui.adsabs.harvard.edu/abs/2019MNRAS.482.1525V}
}

@ARTICLE{Pizzuti_2021,
       author = {{Pizzuti}, Lorenzo and {Saltas}, Ippocratis D. and {Amendola}, Luca},
        title = "{MG-MAMPOSST: a code to test modifications of gravity with internal kinematics and lensing analyses of galaxy clusters}",
      journal = {\mnras},
         year = 2021,
        month = sep,
       volume = {506},
       number = {1},
        pages = {595-612},
          doi = {10.1093/mnras/stab1727},
archivePrefix = {arXiv},
       eprint = {2011.15089},
 primaryClass = {astro-ph.CO},
       adsurl = {https://ui.adsabs.harvard.edu/abs/2021MNRAS.506..595P}
}

@article{Rosati_2014_CLASH,
       author = {{Rosati}, P. and {Balestra}, I. and {Grillo}, C. and {Mercurio}, A. and {Nonino}, M. and {Biviano}, A. and {Girardi}, M. and {Vanzella}, E. and {Clash-VLT Team}},
        title = "{CLASH-VLT: A VIMOS Large Programme to Map the Dark Matter Mass Distribution in Galaxy Clusters and Probe Distant Lensed Galaxies}",
      journal = {The Messenger},
         year = 2014,
        month = dec,
       volume = {158},
        pages = {48-53},
       adsurl = {https://ui.adsabs.harvard.edu/abs/2014Msngr.158...48R}
}

@ARTICLE{Bonamigo_2018_RXCJ2248_M0416_M1206,
       author = {{Bonamigo}, M. and {Grillo}, C. and {Ettori}, S. and {Caminha}, G.~B. and {Rosati}, P. and {Mercurio}, A. and {Munari}, E. and {Annunziatella}, M. and {Balestra}, I. and {Lombardi}, M.},
        title = "{Dissection of the Collisional and Collisionless Mass Components in a Mini Sample of CLASH and HFF Massive Galaxy Clusters at z {\ensuremath{\approx}} 0.4}",
      journal = {\apj},
         year = 2018,
        month = sep,
       volume = {864},
       number = {1},
          eid = {98},
        pages = {98},
          doi = {10.3847/1538-4357/aad4a7},
archivePrefix = {arXiv},
       eprint = {1807.10286},
 primaryClass = {astro-ph.GA},
       adsurl = {https://ui.adsabs.harvard.edu/abs/2018ApJ...864...98B}
}

@ARTICLE{Sartoris_2020_AS1063,
       author = {{Sartoris}, B. and {Biviano}, A. and {Rosati}, P. and {Mercurio}, A. and {Grillo}, C. and {Ettori}, S. and {Nonino}, M. and {Umetsu}, K. and {Bergamini}, P. and {Caminha}, G.~B. and {Girardi}, M.},
        title = "{CLASH-VLT: a full dynamical reconstruction of the mass profile of Abell S1063 from 1 kpc out to the virial radius}",
      journal = {\aap},
         year = 2020,
        month = may,
       volume = {637},
          eid = {A34},
        pages = {A34},
          doi = {10.1051/0004-6361/202037521},
archivePrefix = {arXiv},
       eprint = {2003.08475},
 primaryClass = {astro-ph.CO},
       adsurl = {https://ui.adsabs.harvard.edu/abs/2020A&A...637A..34S}
}

@ARTICLE{NFW_1997_DMprofile,
       author = {{Navarro}, Julio F. and {Frenk}, Carlos S. and {White}, Simon D.~M.},
        title = "{A Universal Density Profile from Hierarchical Clustering}",
      journal = {\apj},
         year = 1997,
        month = dec,
       volume = {490},
       number = {2},
        pages = {493-508},
          doi = {10.1086/304888},
archivePrefix = {arXiv},
       eprint = {astro-ph/9611107},
 primaryClass = {astro-ph},
       adsurl = {https://ui.adsabs.harvard.edu/abs/1997ApJ...490..493N}
}

@ARTICLE{Hernquist_1990_profile,
       author = {{Hernquist}, Lars},
        title = "{An Analytical Model for Spherical Galaxies and Bulges}",
      journal = {\apj},
         year = 1990,
        month = jun,
       volume = {356},
        pages = {359},
          doi = {10.1086/168845},
       adsurl = {https://ui.adsabs.harvard.edu/abs/1990ApJ...356..359H}
}

@INPROCEEDINGS{Bacon_2010_MUSEinstrument,
       author = {{Bacon}, R. and {Accardo}, M. and {Adjali}, L. and {Anwand}, H. and {Bauer}, S. and {Biswas}, I. and {Blaizot}, J. and {Boudon}, D. and {Brau-Nogue}, S. and {Brinchmann}, J. and {Caillier}, P. and {Capoani}, L. and {Carollo}, C.~M. and {Contini}, T. and {Couderc}, P. and {Daguis{\'e}}, E. and {Deiries}, S. and {Delabre}, B. and {Dreizler}, S. and {Dubois}, J. and {Dupieux}, M. and {Dupuy}, C. and {Emsellem}, E. and {Fechner}, T. and {Fleischmann}, A. and {Fran{\c{c}}ois}, M. and {Gallou}, G. and {Gharsa}, T. and {Glindemann}, A. and {Gojak}, D. and {Guiderdoni}, B. and {Hansali}, G. and {Hahn}, T. and {Jarno}, A. and {Kelz}, A. and {Koehler}, C. and {Kosmalski}, J. and {Laurent}, F. and {Le Floch}, M. and {Lilly}, S.~J. and {Lizon}, J. -L. and {Loupias}, M. and {Manescau}, A. and {Monstein}, C. and {Nicklas}, H. and {Olaya}, J. -C. and {Pares}, L. and {Pasquini}, L. and {P{\'e}contal-Rousset}, A. and {Pell{\'o}}, R. and {Petit}, C. and {Popow}, E. and {Reiss}, R. and {Remillieux}, A. and {Renault}, E. and {Roth}, M. and {Rupprecht}, G. and {Serre}, D. and {Schaye}, J. and {Soucail}, G. and {Steinmetz}, M. and {Streicher}, O. and {Stuik}, R. and {Valentin}, H. and {Vernet}, J. and {Weilbacher}, P. and {Wisotzki}, L. and {Yerle}, N.},
        title = "{The MUSE second-generation VLT instrument}",
    booktitle = {Ground-based and Airborne Instrumentation for Astronomy III},
         year = 2010,
       editor = {{McLean}, Ian S. and {Ramsay}, Suzanne K. and {Takami}, Hideki},
       series = {Society of Photo-Optical Instrumentation Engineers (SPIE) Conference Series},
       volume = {7735},
        month = jul,
          eid = {773508},
        pages = {773508},
          doi = {10.1117/12.856027},
archivePrefix = {arXiv},
       eprint = {2211.16795},
 primaryClass = {astro-ph.IM},
       adsurl = {https://ui.adsabs.harvard.edu/abs/2010SPIE.7735E..08B}
}

@BOOK{GalacticDynamics,
       author = {{Binney}, James and {Tremaine}, Scott},
        title = "{Galactic dynamics}",
         year = 1987,
       adsurl = {https://ui.adsabs.harvard.edu/abs/1987gady.book.....B}
}

@ARTICLE{Caminha_2016_AS1063,
       author = {{Caminha}, G.~B. and {Grillo}, C. and {Rosati}, P. and {Balestra}, I. and {Karman}, W. and {Lombardi}, M. and {Mercurio}, A. and {Nonino}, M. and {Tozzi}, P. and {Zitrin}, A. and {Biviano}, A. and {Girardi}, M. and {Koekemoer}, A.~M. and {Melchior}, P. and {Meneghetti}, M. and {Munari}, E. and {Suyu}, S.~H. and {Umetsu}, K. and {Annunziatella}, M. and {Borgani}, S. and {Broadhurst}, T. and {Caputi}, K.~I. and {Coe}, D. and {Delgado-Correal}, C. and {Ettori}, S. and {Fritz}, A. and {Frye}, B. and {Gobat}, R. and {Maier}, C. and {Monna}, A. and {Postman}, M. and {Sartoris}, B. and {Seitz}, S. and {Vanzella}, E. and {Ziegler}, B.},
        title = "{CLASH-VLT: A highly precise strong lensing model of the galaxy cluster RXC J2248.7-4431 (Abell S1063) and prospects for cosmography}",
      journal = {\aap},
         year = 2016,
        month = mar,
       volume = {587},
          eid = {A80},
        pages = {A80},
          doi = {10.1051/0004-6361/201527670},
archivePrefix = {arXiv},
       eprint = {1512.04555},
 primaryClass = {astro-ph.CO},
       adsurl = {https://ui.adsabs.harvard.edu/abs/2016A&A...587A..80C}
}

@ARTICLE{Merten_2015_WLmasses,
       author = {{Merten}, J. and {Meneghetti}, M. and {Postman}, M. and {Umetsu}, K. and {Zitrin}, A. and {Medezinski}, E. and {Nonino}, M. and {Koekemoer}, A. and {Melchior}, P. and {Gruen}, D. and {Moustakas}, L.~A. and {Bartelmann}, M. and {Host}, O. and {Donahue}, M. and {Coe}, D. and {Molino}, A. and {Jouvel}, S. and {Monna}, A. and {Seitz}, S. and {Czakon}, N. and {Lemze}, D. and {Sayers}, J. and {Balestra}, I. and {Rosati}, P. and {Ben{\'\i}tez}, N. and {Biviano}, A. and {Bouwens}, R. and {Bradley}, L. and {Broadhurst}, T. and {Carrasco}, M. and {Ford}, H. and {Grillo}, C. and {Infante}, L. and {Kelson}, D. and {Lahav}, O. and {Massey}, R. and {Moustakas}, J. and {Rasia}, E. and {Rhodes}, J. and {Vega}, J. and {Zheng}, W.},
        title = "{CLASH: The Concentration-Mass Relation of Galaxy Clusters}",
      journal = {\apj},
         year = 2015,
        month = jun,
       volume = {806},
       number = {1},
          eid = {4},
        pages = {4},
          doi = {10.1088/0004-637X/806/1/4},
archivePrefix = {arXiv},
       eprint = {1404.1376},
 primaryClass = {astro-ph.CO},
       adsurl = {https://ui.adsabs.harvard.edu/abs/2015ApJ...806....4M}
}

@ARTICLE{Umetsu_2018_CLASHmassWL,
       author = {{Umetsu}, Keiichi and {Sereno}, Mauro and {Tam}, Sut-Ieng and {Chiu}, I. -Non and {Fan}, Zuhui and {Ettori}, Stefano and {Gruen}, Daniel and {Okumura}, Teppei and {Medezinski}, Elinor and {Donahue}, Megan and {Meneghetti}, Massimo and {Frye}, Brenda and {Koekemoer}, Anton and {Broadhurst}, Tom and {Zitrin}, Adi and {Balestra}, Italo and {Ben{\'\i}tez}, Narciso and {Higuchi}, Yuichi and {Melchior}, Peter and {Mercurio}, Amata and {Merten}, Julian and {Molino}, Alberto and {Nonino}, Mario and {Postman}, Marc and {Rosati}, Piero and {Sayers}, Jack and {Seitz}, Stella},
        title = "{The Projected Dark and Baryonic Ellipsoidal Structure of 20 CLASH Galaxy Clusters}",
      journal = {\apj},
         year = 2018,
        month = jun,
       volume = {860},
       number = {2},
          eid = {104},
        pages = {104},
          doi = {10.3847/1538-4357/aac3d9},
archivePrefix = {arXiv},
       eprint = {1804.00664},
 primaryClass = {astro-ph.CO},
       adsurl = {https://ui.adsabs.harvard.edu/abs/2018ApJ...860..104U}
}

@ARTICLE{Biviano_2021_GOGREEN&CLUMPS,
       author = {{Biviano}, A. and {van der Burg}, R.~F.~J. and {Balogh}, M.~L. and {Munari}, E. and {Cooper}, M.~C. and {De Lucia}, G. and {Demarco}, R. and {Jablonka}, P. and {Muzzin}, A. and {Nantais}, J. and {Old}, L.~J. and {Rudnick}, G. and {Vulcani}, B. and {Wilson}, G. and {Yee}, H.~K.~C. and {Zaritsky}, D. and {Cerulo}, P. and {Chan}, J. and {Finoguenov}, A. and {Gilbank}, D. and {Lidman}, C. and {Pintos-Castro}, I. and {Shipley}, H.},
        title = "{The GOGREEN survey: Internal dynamics of clusters of galaxies at redshift 0.9-1.4}",
      journal = {\aap},
         year = 2021,
        month = jun,
       volume = {650},
          eid = {A105},
        pages = {A105},
          doi = {10.1051/0004-6361/202140564},
archivePrefix = {arXiv},
       eprint = {2104.01183},
 primaryClass = {astro-ph.CO},
       adsurl = {https://ui.adsabs.harvard.edu/abs/2021A&A...650A.105B}
}

@ARTICLE{Mamon_2013_MAMPOSSt,
       author = {{Mamon}, Gary A. and {Biviano}, Andrea and {Bou{\'e}}, Gwena{\"e}l},
        title = "{MAMPOSSt: Modelling Anisotropy and Mass Profiles of Observed Spherical Systems - I. Gaussian 3D velocities}",
      journal = {\mnras},
         year = 2013,
        month = mar,
       volume = {429},
       number = {4},
        pages = {3079-3098},
          doi = {10.1093/mnras/sts565},
archivePrefix = {arXiv},
       eprint = {1212.1455},
 primaryClass = {astro-ph.CO},
       adsurl = {https://ui.adsabs.harvard.edu/abs/2013MNRAS.429.3079M}
}

@ARTICLE{Tiret_2007_betamodel,
       author = {{Tiret}, O. and {Combes}, F. and {Angus}, G.~W. and {Famaey}, B. and {Zhao}, H.~S.},
        title = "{Velocity dispersion around ellipticals in MOND}",
      journal = {\aap},
         year = 2007,
        month = dec,
       volume = {476},
       number = {1},
        pages = {L1-L4},
          doi = {10.1051/0004-6361:20078569},
archivePrefix = {arXiv},
       eprint = {0710.4070},
 primaryClass = {astro-ph},
       adsurl = {https://ui.adsabs.harvard.edu/abs/2007A&A...476L...1T}
}

@ARTICLE{Mamon_2019_WINGSanisotropy,
       author = {{Mamon}, G.~A. and {Cava}, A. and {Biviano}, A. and {Moretti}, A. and {Poggianti}, B. and {Bettoni}, D.},
        title = "{Structural and dynamical modeling of WINGS clusters. II. The orbital anisotropies of elliptical, spiral, and lenticular galaxies}",
      journal = {\aap},
         year = 2019,
        month = nov,
       volume = {631},
          eid = {A131},
        pages = {A131},
          doi = {10.1051/0004-6361/201935081},
archivePrefix = {arXiv},
       eprint = {1901.06393},
 primaryClass = {astro-ph.GA},
       adsurl = {https://ui.adsabs.harvard.edu/abs/2019A&A...631A.131M}
}

@ARTICLE{Einstein_1916_GR,
       author = {{Einstein}, A.},
        title = "{Die Grundlage der allgemeinen Relativit{\"a}tstheorie}",
      journal = {Annalen der Physik},
         year = 1916,
        month = jan,
       volume = {354},
       number = {7},
        pages = {769-822},
          doi = {10.1002/andp.19163540702},
       adsurl = {https://ui.adsabs.harvard.edu/abs/1916AnP...354..769E}
}

@BOOK{McVittie_1965_GRandCosm_book,
       author = {{McVittie}, G.~C.},
        title = "{General relativity and cosmology}",
         year = 1965,
       adsurl = {https://ui.adsabs.harvard.edu/abs/1965grc..book.....M}
}

@BOOK{Weinberg_1972_Grav_Cosm_book,
       author = {{Weinberg}, Steven},
        title = "{Gravitation and Cosmology: Principles and Applications of the General Theory of Relativity}",
         year = 1972,
       adsurl = {https://ui.adsabs.harvard.edu/abs/1972gcpa.book.....W}
}

@ARTICLE{Stiavelli_1993_gravz_ellipticals,
       author = {{Stiavelli}, Massimo and {Setti}, Giancarlo},
        title = "{Non-equilibrium motions in galaxies and gravitational redshift.}",
      journal = {\mnras},
         year = 1993,
        month = jun,
       volume = {262},
        pages = {L51-L54},
          doi = {10.1093/mnras/262.1.L51},
       adsurl = {https://ui.adsabs.harvard.edu/abs/1993MNRAS.262L..51S}
}

@ARTICLE{Kim_2004_gravzsimulations_clusters,
       author = {{Kim}, Young-Rae and {Croft}, Rupert A.~C.},
        title = "{Gravitational Redshifts in Simulated Galaxy Clusters}",
      journal = {\apj},
         year = 2004,
        month = may,
       volume = {607},
       number = {1},
        pages = {164-174},
          doi = {10.1086/383218},
archivePrefix = {arXiv},
       eprint = {astro-ph/0402047},
 primaryClass = {astro-ph},
       adsurl = {https://ui.adsabs.harvard.edu/abs/2004ApJ...607..164K}
}

@ARTICLE{Cappi_1995_gravzclusters,
       author = {{Cappi}, A.},
        title = "{Gravitational redshift in galaxy clusters.}",
      journal = {\aap},
         year = 1995,
        month = sep,
       volume = {301},
        pages = {6},
       adsurl = {https://ui.adsabs.harvard.edu/abs/1995A&A...301....6C}
}

@ARTICLE{Broadhurst_2000_gravzICM,
       author = {{Broadhurst}, Tom and {Scannapieco}, Evan},
        title = "{Detecting the Gravitational Redshift of Cluster Gas}",
      journal = {\apj},
         year = 2000,
        month = apr,
       volume = {533},
       number = {2},
        pages = {L93-L97},
          doi = {10.1086/312630},
archivePrefix = {arXiv},
       eprint = {astro-ph/9912412},
 primaryClass = {astro-ph},
       adsurl = {https://ui.adsabs.harvard.edu/abs/2000ApJ...533L..93B}
}

@ARTICLE{Wojtak_2011_gravzSDSS,
       author = {{Wojtak}, Rados{\l}aw and {Hansen}, Steen H. and {Hjorth}, Jens},
        title = "{Gravitational redshift of galaxies in clusters as predicted by general relativity}",
      journal = {\nat},
         year = 2011,
        month = sep,
       volume = {477},
       number = {7366},
        pages = {567-569},
          doi = {10.1038/nature10445},
archivePrefix = {arXiv},
       eprint = {1109.6571},
 primaryClass = {astro-ph.CO},
       adsurl = {https://ui.adsabs.harvard.edu/abs/2011Natur.477..567W}
}

@ARTICLE{Cai_2017_gravz_zspacedistorsions,
       author = {{Cai}, Yan-Chuan and {Kaiser}, Nick and {Cole}, Shaun and {Frenk}, Carlos},
        title = "{Gravitational redshift and asymmetric redshift-space distortions for stacked clusters}",
      journal = {\mnras},
         year = 2017,
        month = jun,
       volume = {468},
       number = {2},
        pages = {1981-1993},
          doi = {10.1093/mnras/stx469},
archivePrefix = {arXiv},
       eprint = {1609.04864},
 primaryClass = {astro-ph.CO},
       adsurl = {https://ui.adsabs.harvard.edu/abs/2017MNRAS.468.1981C}
}

@INCOLLECTION{Nottale_1990_gravztheory_last,
       author = {{Nottale}, Laurent},
        title = "{Gravitational Redshifts and Lensing by Large Scale Structures}",
    booktitle = {Gravitational Lensing},
         year = 1990,
       editor = {{Mellier}, Yannick and {Fort}, Bernard and {Soucail}, Genevieve},
       volume = {360},
        pages = {29},
          doi = {10.1007/BFb0009230},
       adsurl = {https://ui.adsabs.harvard.edu/abs/1990LNP...360...29N}
}

@ARTICLE{Croft_2013_gravz_zspacedistorsions,
       author = {{Croft}, Rupert A.~C.},
        title = "{Gravitational redshifts from large-scale structure}",
      journal = {\mnras},
         year = 2013,
        month = oct,
       volume = {434},
       number = {4},
        pages = {3008-3017},
          doi = {10.1093/mnras/stt1223},
archivePrefix = {arXiv},
       eprint = {1304.4124},
 primaryClass = {astro-ph.CO},
       adsurl = {https://ui.adsabs.harvard.edu/abs/2013MNRAS.434.3008C}
}

@ARTICLE{Jimeno_2015_gravz,
       author = {{Jimeno}, Pablo and {Broadhurst}, Tom and {Coupon}, Jean and {Umetsu}, Keiichi and {Lazkoz}, Ruth},
        title = "{Comparing gravitational redshifts of SDSS galaxy clusters with the magnified redshift enhancement of background BOSS galaxies}",
      journal = {\mnras},
         year = 2015,
        month = apr,
       volume = {448},
       number = {3},
        pages = {1999-2012},
          doi = {10.1093/mnras/stv117},
archivePrefix = {arXiv},
       eprint = {1410.6050},
 primaryClass = {astro-ph.CO},
       adsurl = {https://ui.adsabs.harvard.edu/abs/2015MNRAS.448.1999J}
}

@ARTICLE{DominguezRomero_2012_gravz,
       author = {{Dom{\'\i}nguez Romero}, Mariano Javier de Le{\'o}n and {Garc{\'\i}a Lambas}, Diego and {Muriel}, Hern{\'a}n.},
        title = "{An improved method for the identification of galaxy systems: measuring the gravitational redshift by dark matter haloes}",
      journal = {\mnras},
         year = 2012,
        month = nov,
       volume = {427},
       number = {1},
        pages = {L6-L10},
          doi = {10.1111/j.1745-3933.2012.01326.x},
       adsurl = {https://ui.adsabs.harvard.edu/abs/2012MNRAS.427L...6D}
}

@ARTICLE{Nottale_1983_gravztheory3,
       author = {{Nottale}, L.},
        title = "{Perturbation of the magnitude-redshift relation in an inhomogeneous relativistic model. III - Redshift effect intrinsic to clusters of galaxies}",
      journal = {\aap},
         year = 1983,
        month = feb,
       volume = {118},
       number = {1},
        pages = {85-89},
       adsurl = {https://ui.adsabs.harvard.edu/abs/1983A&A...118...85N}
}

@ARTICLE{Nottale_1982_gravztheory1,
       author = {{Nottale}, L.},
        title = "{Perturbation of the magnitude-redshift relation in an inhomogeneous relativistic model - The redshift equations}",
      journal = {\aap},
         year = 1982,
        month = jun,
       volume = {110},
       number = {1},
        pages = {9-17},
       adsurl = {https://ui.adsabs.harvard.edu/abs/1982A&A...110....9N}
}

@ARTICLE{Nottale_1982_gravztheory2,
       author = {{Nottale}, L.},
        title = "{Perturbation of the magnitude-redshift relation in an inhomogeneous relativistic model. II - Correction to the Hubble law behind clusters}",
      journal = {\aap},
         year = 1982,
        month = oct,
       volume = {114},
       number = {2},
        pages = {261-269},
       adsurl = {https://ui.adsabs.harvard.edu/abs/1982A&A...114..261N}
}

@ARTICLE{Adam_1959_gravz_solarlimb,
       author = {{Adam}, M.~G.},
        title = "{A new determination of the centre to limb change in solar wave-lengths}",
      journal = {\mnras},
         year = 1959,
        month = jan,
       volume = {119},
        pages = {460},
          doi = {10.1093/mnras/119.5.460},
       adsurl = {https://ui.adsabs.harvard.edu/abs/1959MNRAS.119..460A}
}

@PHDTHESIS{Brault_1962_gravz_solar,
       author = {{Brault}, James William},
        title = "{The Gravitational Red Shift in the Solar Spectrum.}",
       school = {Princeton University, New Jersey},
         year = 1962,
        month = jan,
       adsurl = {https://ui.adsabs.harvard.edu/abs/1962PhDT........57B}
}

@ARTICLE{Blamont_1961_gravz_solar,
       author = {{Blamont}, J.~E. and {Roddier}, F.},
        title = "{Precise Observation of the Profile of the Fraunhofer Strontium Resonance Line. Evidence for the Gravitational Red Shift on the Sun}",
      journal = {\prl},
         year = 1961,
        month = dec,
       volume = {7},
       number = {12},
        pages = {437-439},
          doi = {10.1103/PhysRevLett.7.437},
       adsurl = {https://ui.adsabs.harvard.edu/abs/1961PhRvL...7..437B}
}

@ARTICLE{Popper_1954_gravzWD,
       author = {{Popper}, Daniel M.},
        title = "{Red Shift in the Spectrum of 40 Eridani B.}",
      journal = {\apj},
         year = 1954,
        month = sep,
       volume = {120},
        pages = {316},
          doi = {10.1086/145916},
       adsurl = {https://ui.adsabs.harvard.edu/abs/1954ApJ...120..316P}
}

@ARTICLE{Greenstein_1967_gravzWD,
       author = {{Greenstein}, Jesse L. and {Trimble}, Virginia L.},
        title = "{The Einstein Redshift in White Dwarfs}",
      journal = {\apj},
         year = 1967,
        month = aug,
       volume = {149},
        pages = {283},
          doi = {10.1086/149254},
       adsurl = {https://ui.adsabs.harvard.edu/abs/1967ApJ...149..283G}
}

@ARTICLE{Wiese_1971_gravzWD,
       author = {{Wiese}, W.~L. and {Kelleher}, D.~E.},
        title = "{On the Cause of the Redshifts in White-Dwarf Spectra}",
      journal = {\apj},
         year = 1971,
        month = jun,
       volume = {166},
        pages = {L59},
          doi = {10.1086/180739},
       adsurl = {https://ui.adsabs.harvard.edu/abs/1971ApJ...166L..59W}
}

@ARTICLE{Pound_1960_gravzfromground,
       author = {{Pound}, R.~V. and {Rebka}, G.~A.},
        title = "{Apparent Weight of Photons}",
      journal = {\prl},
         year = 1960,
        month = apr,
       volume = {4},
       number = {7},
        pages = {337-341},
          doi = {10.1103/PhysRevLett.4.337},
       adsurl = {https://ui.adsabs.harvard.edu/abs/1960PhRvL...4..337P}
}

@ARTICLE{DiDio_2025_gravz_fullGR,
       author = {{Di Dio}, Enea and {Castello}, Sveva and {Bonvin}, Camille},
        title = "{Gravitational redshift from galaxy clusters {\textemdash} a relativistic approach}",
      journal = {\jcap},
         year = 2025,
        month = jul,
       volume = {2025},
       number = {7},
          eid = {080},
        pages = {080},
          doi = {10.1088/1475-7516/2025/07/080},
archivePrefix = {arXiv},
       eprint = {2503.11585},
 primaryClass = {astro-ph.CO},
       adsurl = {https://ui.adsabs.harvard.edu/abs/2025JCAP...07..080D}
}

@ARTICLE{Kaiser_2013_gravz_contributions,
       author = {{Kaiser}, Nick},
        title = "{Measuring gravitational redshifts in galaxy clusters}",
      journal = {\mnras},
         year = 2013,
        month = oct,
       volume = {435},
       number = {2},
        pages = {1278-1286},
          doi = {10.1093/mnras/stt1370},
archivePrefix = {arXiv},
       eprint = {1303.3663},
 primaryClass = {astro-ph.CO},
       adsurl = {https://ui.adsabs.harvard.edu/abs/2013MNRAS.435.1278K}
}

@ARTICLE{AguirreTagliaferro_2021_MAMPOSStvalidationNbodysim,
       author = {{Aguirre Tagliaferro}, T. and {Biviano}, A. and {De Lucia}, G. and {Munari}, E. and {Garcia Lambas}, D.},
        title = "{Dynamical analysis of clusters of galaxies from cosmological simulations}",
      journal = {\aap},
         year = 2021,
        month = aug,
       volume = {652},
          eid = {A90},
        pages = {A90},
          doi = {10.1051/0004-6361/202140326},
archivePrefix = {arXiv},
       eprint = {2105.09126},
 primaryClass = {astro-ph.CO},
       adsurl = {https://ui.adsabs.harvard.edu/abs/2021A&A...652A..90A}
}

@ARTICLE{Read_2021_MAMPOSStvalidationNbodysim,
       author = {{Read}, J.~I. and {Mamon}, G.~A. and {Vasiliev}, E. and {Watkins}, L.~L. and {Walker}, M.~G. and {Pe{\~n}arrubia}, J. and {Wilkinson}, M. and {Dehnen}, W. and {Das}, P.},
        title = "{Breaking beta: a comparison of mass modelling methods for spherical systems}",
      journal = {\mnras},
         year = 2021,
        month = feb,
       volume = {501},
       number = {1},
        pages = {978-993},
          doi = {10.1093/mnras/staa3663},
archivePrefix = {arXiv},
       eprint = {2011.09493},
 primaryClass = {astro-ph.GA},
       adsurl = {https://ui.adsabs.harvard.edu/abs/2021MNRAS.501..978R}
}

@ARTICLE{Maraboli_2026_CLASHanisotropy,
       author = {{Maraboli}, E. and {Biviano}, A. and {Grillo}, C. and {Mercurio}, A. and {Pizzuti}, L. and {Rosati}, P. and {D'Addona}, M.},
        title = "{CLASH-VLT velocity anisotropy profiles in a stack of massive galaxy clusters}",
      journal = {arXiv e-prints},
         year = 2026,
        month = feb,
          eid = {arXiv:2602.15934},
        pages = {arXiv:2602.15934},
          doi = {10.48550/arXiv.2602.15934},
archivePrefix = {arXiv},
       eprint = {2602.15934},
 primaryClass = {astro-ph.GA},
       adsurl = {https://ui.adsabs.harvard.edu/abs/2026arXiv260215934M}
}

@ARTICLE{Kass_1995_BICsignificance,
       author = {{Kass}, R. E. and {Rafferty}, A. E.},
        title = "{Bayes factors}",
      journal = {J. of Am. Stat. Assoc.},
         year = 1995,
       volume = {90},
        pages = {773-795}
}

@ARTICLE{Schwartz_1978_BIC,
       author = {{Schwarz}, G. E.},
        title = "{Estimating the dimension of a model}",
      journal = {Annals of statistics},
         year = 1978,
       volume = {6},
        pages = {461–464}
}

@ARTICLE{Akaike_1973_AIC,
       author = {{Akaike}, H.},
        title = "{Information theory and an extension of the maximum likelihood principle}",
      journal = {Proceedings of the Second International Symposium on Information Theory},
         year = 1973,
        pages = {267}
}

@ARTICLE{Pizzuti_2023_MGMAMPOSSt,
       author = {{Pizzuti}, Lorenzo and {Saltas}, Ippocratis and {Biviano}, Andrea and {Mamon}, Gary and {Amendola}, Luca},
        title = "{MG-MAMPOSSt, a Fortran code to test gravity at galaxy-cluster scales}",
      journal = {The Journal of Open Source Software},
         year = 2023,
        month = jan,
       volume = {8},
       number = {81},
          eid = {4800},
        pages = {4800},
          doi = {10.21105/joss.04800},
archivePrefix = {arXiv},
       eprint = {2201.07194},
 primaryClass = {astro-ph.CO},
       adsurl = {https://ui.adsabs.harvard.edu/abs/2023JOSS....8.4800P}
}

@ARTICLE{York_2000_SDSS,
       author = {{York}, Donald G. and {Adelman}, J. and {Anderson}, Jr., John E. and {Anderson}, Scott F. and {Annis}, James and {Bahcall}, Neta A. and {Bakken}, J.~A. and {Barkhouser}, Robert and {Bastian}, Steven and {Berman}, Eileen and {Boroski}, William N. and {Bracker}, Steve and {Briegel}, Charlie and {Briggs}, John W. and {Brinkmann}, J. and {Brunner}, Robert and {Burles}, Scott and {Carey}, Larry and {Carr}, Michael A. and {Castander}, Francisco J. and {Chen}, Bing and {Colestock}, Patrick L. and {Connolly}, A.~J. and {Crocker}, J.~H. and {Csabai}, Istv{\'a}n and {Czarapata}, Paul C. and {Davis}, John Eric and {Doi}, Mamoru and {Dombeck}, Tom and {Eisenstein}, Daniel and {Ellman}, Nancy and {Elms}, Brian R. and {Evans}, Michael L. and {Fan}, Xiaohui and {Federwitz}, Glenn R. and {Fiscelli}, Larry and {Friedman}, Scott and {Frieman}, Joshua A. and {Fukugita}, Masataka and {Gillespie}, Bruce and {Gunn}, James E. and {Gurbani}, Vijay K. and {de Haas}, Ernst and {Haldeman}, Merle and {Harris}, Frederick H. and {Hayes}, J. and {Heckman}, Timothy M. and {Hennessy}, G.~S. and {Hindsley}, Robert B. and {Holm}, Scott and {Holmgren}, Donald J. and {Huang}, Chi-hao and {Hull}, Charles and {Husby}, Don and {Ichikawa}, Shin-Ichi and {Ichikawa}, Takashi and {Ivezi{\'c}}, {\v{Z}}eljko and {Kent}, Stephen and {Kim}, Rita S.~J. and {Kinney}, E. and {Klaene}, Mark and {Kleinman}, A.~N. and {Kleinman}, S. and {Knapp}, G.~R. and {Korienek}, John and {Kron}, Richard G. and {Kunszt}, Peter Z. and {Lamb}, D.~Q. and {Lee}, B. and {Leger}, R. French and {Limmongkol}, Siriluk and {Lindenmeyer}, Carl and {Long}, Daniel C. and {Loomis}, Craig and {Loveday}, Jon and {Lucinio}, Rich and {Lupton}, Robert H. and {MacKinnon}, Bryan and {Mannery}, Edward J. and {Mantsch}, P.~M. and {Margon}, Bruce and {McGehee}, Peregrine and {McKay}, Timothy A. and {Meiksin}, Avery and {Merelli}, Aronne and {Monet}, David G. and {Munn}, Jeffrey A. and {Narayanan}, Vijay K. and {Nash}, Thomas and {Neilsen}, Eric and {Neswold}, Rich and {Newberg}, Heidi Jo and {Nichol}, R.~C. and {Nicinski}, Tom and {Nonino}, Mario and {Okada}, Norio and {Okamura}, Sadanori and {Ostriker}, Jeremiah P. and {Owen}, Russell and {Pauls}, A. George and {Peoples}, John and {Peterson}, R.~L. and {Petravick}, Donald and {Pier}, Jeffrey R. and {Pope}, Adrian and {Pordes}, Ruth and {Prosapio}, Angela and {Rechenmacher}, Ron and {Quinn}, Thomas R. and {Richards}, Gordon T. and {Richmond}, Michael W. and {Rivetta}, Claudio H. and {Rockosi}, Constance M. and {Ruthmansdorfer}, Kurt and {Sandford}, Dale and {Schlegel}, David J. and {Schneider}, Donald P. and {Sekiguchi}, Maki and {Sergey}, Gary and {Shimasaku}, Kazuhiro and {Siegmund}, Walter A. and {Smee}, Stephen and {Smith}, J. Allyn and {Snedden}, S. and {Stone}, R. and {Stoughton}, Chris and {Strauss}, Michael A. and {Stubbs}, Christopher and {SubbaRao}, Mark and {Szalay}, Alexander S. and {Szapudi}, Istvan and {Szokoly}, Gyula P. and {Thakar}, Anirudda R. and {Tremonti}, Christy and {Tucker}, Douglas L. and {Uomoto}, Alan and {Vanden Berk}, Dan and {Vogeley}, Michael S. and {Waddell}, Patrick and {Wang}, Shu-i. and {Watanabe}, Masaru and {Weinberg}, David H. and {Yanny}, Brian and {Yasuda}, Naoki and {SDSS Collaboration}},
        title = "{The Sloan Digital Sky Survey: Technical Summary}",
      journal = {\aj},
         year = 2000,
        month = sep,
       volume = {120},
       number = {3},
        pages = {1579-1587},
          doi = {10.1086/301513},
archivePrefix = {arXiv},
       eprint = {astro-ph/0006396},
 primaryClass = {astro-ph},
       adsurl = {https://ui.adsabs.harvard.edu/abs/2000AJ....120.1579Y}
}

@ARTICLE{Mpetha_2021_gravzSPIDERS,
       author = {{Mpetha}, C.~T. and {Collins}, C.~A. and {Clerc}, N. and {Finoguenov}, A. and {Peacock}, J.~A. and {Comparat}, J. and {Schneider}, D. and {Capasso}, R. and {Damsted}, S. and {Furnell}, K. and {Merloni}, A. and {Padilla}, N.~D. and {Saro}, A.},
        title = "{Gravitational redshifting of galaxies in the SPIDERS cluster catalogue}",
      journal = {\mnras},
         year = 2021,
        month = may,
       volume = {503},
       number = {1},
        pages = {669-678},
          doi = {10.1093/mnras/stab544},
archivePrefix = {arXiv},
       eprint = {2102.11156},
 primaryClass = {astro-ph.CO},
       adsurl = {https://ui.adsabs.harvard.edu/abs/2021MNRAS.503..669M}
}

@ARTICLE{Rosselli_2023_gravz,
       author = {{Rosselli}, D. and {Marulli}, F. and {Veropalumbo}, A. and {Cimatti}, A. and {Moscardini}, L.},
        title = "{Testing general relativity: New measurements of gravitational redshift in galaxy clusters}",
      journal = {\aap},
         year = 2023,
        month = jan,
       volume = {669},
          eid = {A29},
        pages = {A29},
          doi = {10.1051/0004-6361/202244244},
archivePrefix = {arXiv},
       eprint = {2206.05313},
 primaryClass = {astro-ph.CO},
       adsurl = {https://ui.adsabs.harvard.edu/abs/2023A&A...669A..29R}
}

@ARTICLE{Tsaprazi_2026_gravzsystematics,
       author = {{Tsaprazi}, Eleni and {Lesci}, Giorgio F. and {Marulli}, Federico and {Heavens}, Alan F. and {Maraboli}, Enrico},
        title = "{Cluster gravitational redshifts: uncertainties and survey requirements}",
      journal = {\mnras},
         year = 2026,
        month = jul,
       volume = {549},
       number = {3},
          eid = {stag1049},
        pages = {stag1049},
          doi = {10.1093/mnras/stag1049},
archivePrefix = {arXiv},
       eprint = {2603.25339},
 primaryClass = {astro-ph.CO},
       adsurl = {https://ui.adsabs.harvard.edu/abs/2026MNRAS.549g1049T}
}

@ARTICLE{Mainieri_2024_WST,
       author = {{Mainieri}, Vincenzo and {Anderson}, Richard I. and {Brinchmann}, Jarle and {Cimatti}, Andrea and {Ellis}, Richard S. and {Hill}, Vanessa and {Kneib}, Jean-Paul and {McLeod}, Anna F. and {Opitom}, Cyrielle and {Roth}, Martin M. and {Sanchez-Saez}, Paula and {Smiljanic}, Rodolfo and {Tolstoy}, Eline and {Bacon}, Roland and {Randich}, Sofia and {Adamo}, Angela and {Annibali}, Francesca and {Arevalo}, Patricia and {Audard}, Marc and {Barsanti}, Stefania and {Battaglia}, Giuseppina and {Bayo Aran}, Amelia M. and {Belfiore}, Francesco and {Bellazzini}, Michele and {Bellini}, Emilio and {Beltran}, Maria Teresa and {Berni}, Leda and {Bianchi}, Simone and {Biazzo}, Katia and {Bisero}, Sofia and {Bisogni}, Susanna and {Bland-Hawthorn}, Joss and {Blondin}, Stephane and {Bodensteiner}, Julia and {Boffin}, Henri M.~J. and {Bonito}, Rosaria and {Bono}, Giuseppe and {Bouche}, Nicolas F. and {Bowman}, Dominic and {Braga}, Vittorio F. and {Bragaglia}, Angela and {Branchesi}, Marica and {Brucalassi}, Anna and {Bryant}, Julia J. and {Bryson}, Ian and {Busa}, Innocenza and {Camera}, Stefano and {Carbone}, Carmelita and {Casali}, Giada and {Casali}, Mark and {Casasola}, Viviana and {Castro}, Norberto and {Catelan}, Marcio and {Cavallo}, Lorenzo and {Chiappini}, Cristina and {Cioni}, Maria-Rosa and {Colless}, Matthew and {Colzi}, Laura and {Contarini}, Sofia and {Couch}, Warrick and {D'Ammando}, Filippo and {d'Assignies D.}, William and {D'Orazi}, Valentina and {da Silva}, Ronaldo and {Dainotti}, Maria Giovanna and {Damiani}, Francesco and {Danielski}, Camilla and {De Cia}, Annalisa and {de Jong}, Roelof S. and {Dhawan}, Suhail and {Dierickx}, Philippe and {Driver}, Simon P. and {Dupletsa}, Ulyana and {Escoffier}, Stephanie and {Escorza}, Ana and {Fabrizio}, Michele and {Fiorentino}, Giuliana and {Fontana}, Adriano and {Fontani}, Francesco and {Forero Sanchez}, Daniel and {Franois}, Patrick and {Galindo-Guil}, Francisco Jose and {Gallazzi}, Anna Rita and {Galli}, Daniele and {Garcia}, Miriam and {Garcia-Rojas}, Jorge and {Garilli}, Bianca and {Grand}, Robert and {Guarcello}, Mario Giuseppe and {Hazra}, Nandini and {Helmi}, Amina and {Herrero}, Artemio and {Iglesias}, Daniela and {Ilic}, Dragana and {Irsic}, Vid and {Ivanov}, Valentin D. and {Izzo}, Luca and {Jablonka}, Pascale and {Joachimi}, Benjamin and {Kakkad}, Darshan and {Kamann}, Sebastian and {Koposov}, Sergey and {Kordopatis}, Georges and {Kovacevic}, Andjelka B. and {Kraljic}, Katarina and {Kuncarayakti}, Hanindyo and {Kwon}, Yuna and {La Forgia}, Fiorangela and {Lahav}, Ofer and {Laigle}, Clotilde and {Lazzarin}, Monica and {Leaman}, Ryan and {Leclercq}, Floriane and {Lee}, Khee-Gan and {Lee}, David and {Lehnert}, Matt D. and {Lira}, Paulina and {Loffredo}, Eleonora and {Lucatello}, Sara and {Magrini}, Laura and {Maguire}, Kate and {Mahler}, Guillaume and {Zahra Majidi}, Fatemeh and {Malavasi}, Nicola and {Mannucci}, Filippo and {Marconi}, Marcella and {Martin}, Nicolas and {Marulli}, Federico and {Massari}, Davide and {Matsuno}, Tadafumi and {Mattheee}, Jorryt and {McGee}, Sean and {Merc}, Jaroslav and {Merle}, Thibault and {Miglio}, Andrea and {Migliorini}, Alessandra and {Minchev}, Ivan and {Minniti}, Dante and {Miret-Roig}, Nuria and {Monreal Ibero}, Ana and {Montano}, Federico and {Montet}, Ben T. and {Moresco}, Michele and {Moretti}, Chiara and {Moscardini}, Lauro and {Moya}, Andres and {Mueller}, Oliver and {Nanayakkara}, Themiya and {Nicholl}, Matt and {Nordlander}, Thomas and {Onori}, Francesca and {Padovani}, Marco and {Pala}, Anna Francesca and {Panda}, Swayamtrupta and {Pandey-Pommier}, Mamta and {Pasquini}, Luca and {Pawlak}, Michal and {Pessi}, Priscila J. and {Pisani}, Alice and {Popovic}, Lukav C. and {Prisinzano}, Loredana and {Raddi}, Roberto and {Rainer}, Monica and {Rebassa-Mansergas}, Alberto and {Richard}, Johan and {Rigault}, Mickael and {Rocher}, Antoine and {Romano}, Donatella and {Rosati}, Piero and {Sacco}, Germano and {Sanchez-Janssen}, Ruben and {Sander}, Andreas A.~C. and {Sanders}, Jason L. and {Sargent}, Mark and {Sarpa}, Elena and {Schimd}, Carlo and {Schipani}, Pietro and {Sefusatti}, Emiliano and {Smith}, Graham P. and {Spina}, Lorenzo and {Steinmetz}, Matthias and {Tacchella}, Sandro and {Tautvaisiene}, Grazina and {Theissen}, Christopher and {Thomas}, Guillaume and {Ting}, Yuan-Sen and {Travouillon}, Tony and {Tresse}, Laurence and {Trivedi}, Oem and {Tsantaki}, Maria and {Tsedrik}, Maria and {Urrutia}, Tanya and {Valenti}, Elena and {Van der Swaelmen}, Mathieu and {Van Eck}, Sophie and {Verdiani}, Francesco and {Verdier}, Aurelien and {Vergani}, Susanna Diana and {Verhamme}, Anne and {Vernet}, Joel},
        title = "{The Wide-field Spectroscopic Telescope (WST) Science White Paper}",
      journal = {arXiv e-prints},
         year = 2024,
        month = mar,
          eid = {arXiv:2403.05398},
        pages = {arXiv:2403.05398},
          doi = {10.48550/arXiv.2403.05398},
archivePrefix = {arXiv},
       eprint = {2403.05398},
 primaryClass = {astro-ph.IM},
       adsurl = {https://ui.adsabs.harvard.edu/abs/2024arXiv240305398M}
}

@ARTICLE{Biviano_2025_CLASHanisotropisingle,
       author = {{Biviano}, A. and {Maraboli}, E.~A. and {Pizzuti}, L. and {Rosati}, P. and {Mercurio}, A. and {De Lucia}, G. and {Ragone-Figueroa}, C. and {Grillo}, C. and {Granato}, G.~L. and {Girardi}, M. and {Sartoris}, B. and {Annunziatella}, M.},
        title = "{CLASH-VLT: The variance in the velocity anisotropy profiles of galaxy clusters}",
      journal = {\aap},
         year = 2026,
        month = mar,
       volume = {707},
          eid = {A153},
        pages = {A153},
          doi = {10.1051/0004-6361/202555439},
archivePrefix = {arXiv},
       eprint = {2508.05195},
 primaryClass = {astro-ph.CO},
       adsurl = {https://ui.adsabs.harvard.edu/abs/2026A&A...707A.153B}
}

@ARTICLE{Maraboli_2025_virialquantities,
       author = {{Maraboli}, Enrico and {Grillo}, Claudio and {Bergamini}, Pietro and {Giocoli}, Carlo},
        title = "{Virial quantities of galaxy clusters from extrapolating strong-lensing mass profiles}",
      journal = {\aap},
         year = 2025,
        month = jun,
       volume = {698},
          eid = {A272},
        pages = {A272},
          doi = {10.1051/0004-6361/202554495},
archivePrefix = {arXiv},
       eprint = {2505.07945},
 primaryClass = {astro-ph.CO},
       adsurl = {https://ui.adsabs.harvard.edu/abs/2025A&A...698A.272M}
}

@ARTICLE{Malumuth1992,
       author = {{Malumuth}, Eliot M.},
        title = "{The Distribution of cD Galaxy Peculiar Velocities}",
      journal = {\apj},
         year = 1992,
        month = feb,
       volume = {386},
        pages = {420},
          doi = {10.1086/171028},
       adsurl = {https://ui.adsabs.harvard.edu/abs/1992ApJ...386..420M}
}

@ARTICLE{Lauer2014,
       author = {{Lauer}, Tod R. and {Postman}, Marc and {Strauss}, Michael A. and {Graves}, Genevieve J. and {Chisari}, Nora E.},
        title = "{Brightest Cluster Galaxies at the Present Epoch}",
      journal = {\apj},
         year = 2014,
        month = dec,
       volume = {797},
       number = {2},
          eid = {82},
        pages = {82},
          doi = {10.1088/0004-637X/797/2/82},
archivePrefix = {arXiv},
       eprint = {1407.2260},
 primaryClass = {astro-ph.GA},
       adsurl = {https://ui.adsabs.harvard.edu/abs/2014ApJ...797...82L}
}

@ARTICLE{Benavides_2023_clustersubstructureDS+,
       author = {{Benavides}, Jos{\'e} A. and {Biviano}, Andrea and {Abadi}, Mario G.},
        title = "{DS+: A method for the identification of cluster substructures}",
      journal = {\aap},
         year = 2023,
        month = jan,
       volume = {669},
          eid = {A147},
        pages = {A147},
          doi = {10.1051/0004-6361/202245422},
archivePrefix = {arXiv},
       eprint = {2212.00040},
 primaryClass = {astro-ph.GA},
       adsurl = {https://ui.adsabs.harvard.edu/abs/2023A&A...669A.147B}
}

@ARTICLE{BivianoPizzuti_2026_dynreview,
       author = {{Biviano}, Andrea and {Pizzuti}, Lorenzo and {Diaferio}, Antonaldo},
        title = "{Exploring the dark sector through galaxy dynamics in clusters}",
      journal = {arXiv e-prints},
         year = 2026,
        month = sep,
          eid = {arXiv:2609.05597},
        pages = {arXiv:2609.05597},
          doi = {10.48550/arXiv.2609.05597},
archivePrefix = {arXiv},
       eprint = {2609.05597},
 primaryClass = {astro-ph.CO},
       adsurl = {https://ui.adsabs.harvard.edu/abs/2026arXiv260905597B}
}

@ARTICLE{Wojtak_2013_triaxialityeffects,
       author = {{Wojtak}, Rados{\l}aw},
        title = "{Phase-space shapes of clusters and rich groups of galaxies}",
      journal = {\aap},
         year = 2013,
        month = nov,
       volume = {559},
          eid = {A89},
        pages = {A89},
          doi = {10.1051/0004-6361/201322509},
archivePrefix = {arXiv},
       eprint = {1310.3624},
 primaryClass = {astro-ph.CO},
       adsurl = {https://ui.adsabs.harvard.edu/abs/2013A&A...559A..89W}
}

\onecolumn

\begin{appendix}

\section{Supplementary corner plots}
\begin{figure}
    \centering
    \includegraphics[width=\linewidth]{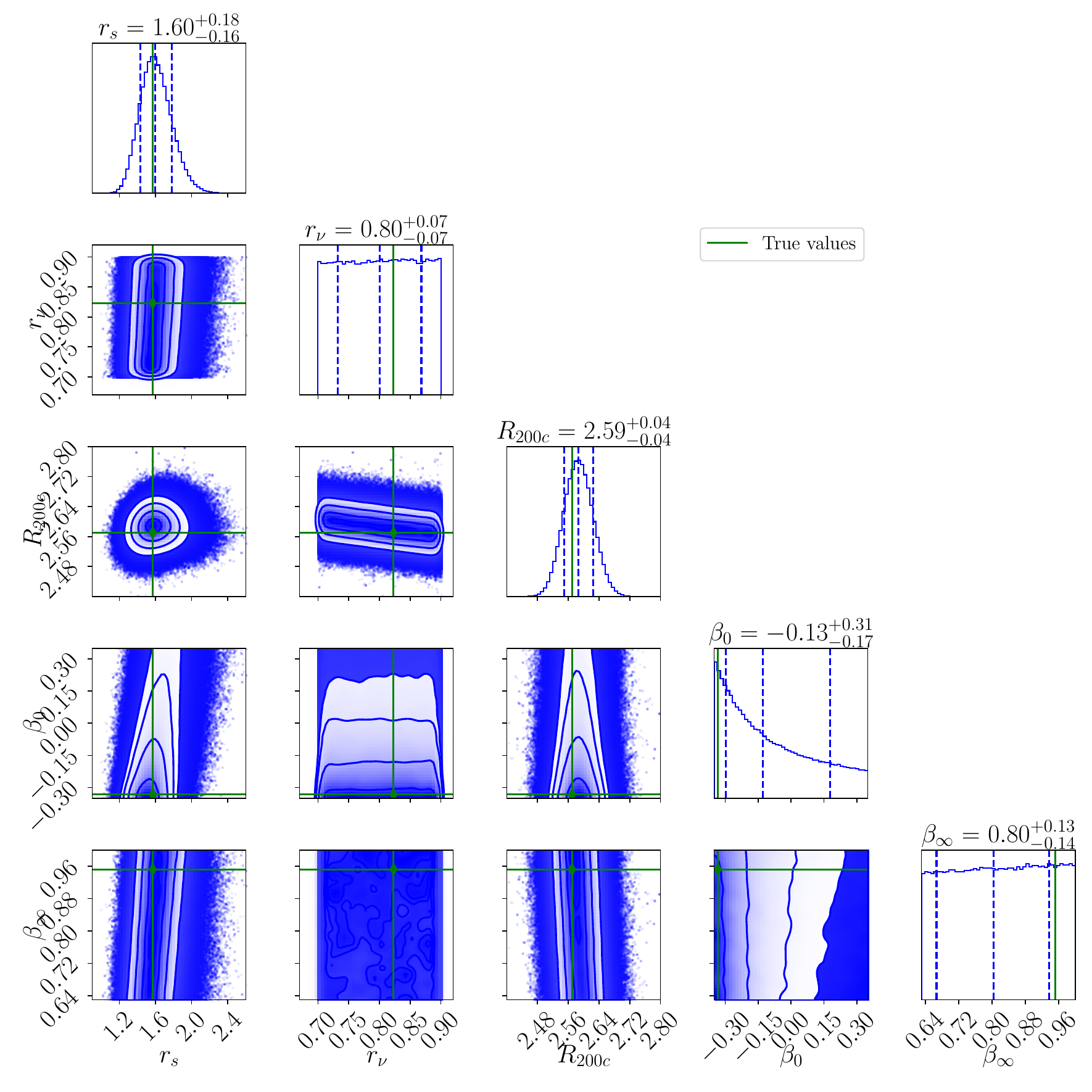}
    \caption{Stacked free parameter posterior distribution of the 5000-member mock galaxy cluster batch analysed through $\mathcal{L}_\mathrm{tot}'=\mathcal{L}_\mathrm{tot}(\Delta_\mathrm{GRS}=0)$ with normal priors (see $\mathcal{L}'_\mathrm{tot}$ entry in Table \ref{tab.priors}) on $r_\nu$, $\beta_0$, and $\beta_\infty$. See Figure \ref{fig.gragasfit} for further details.}
    \label{fig.largeposterior}
\end{figure}

\begin{figure}
    \centering
    \includegraphics[width=\linewidth]{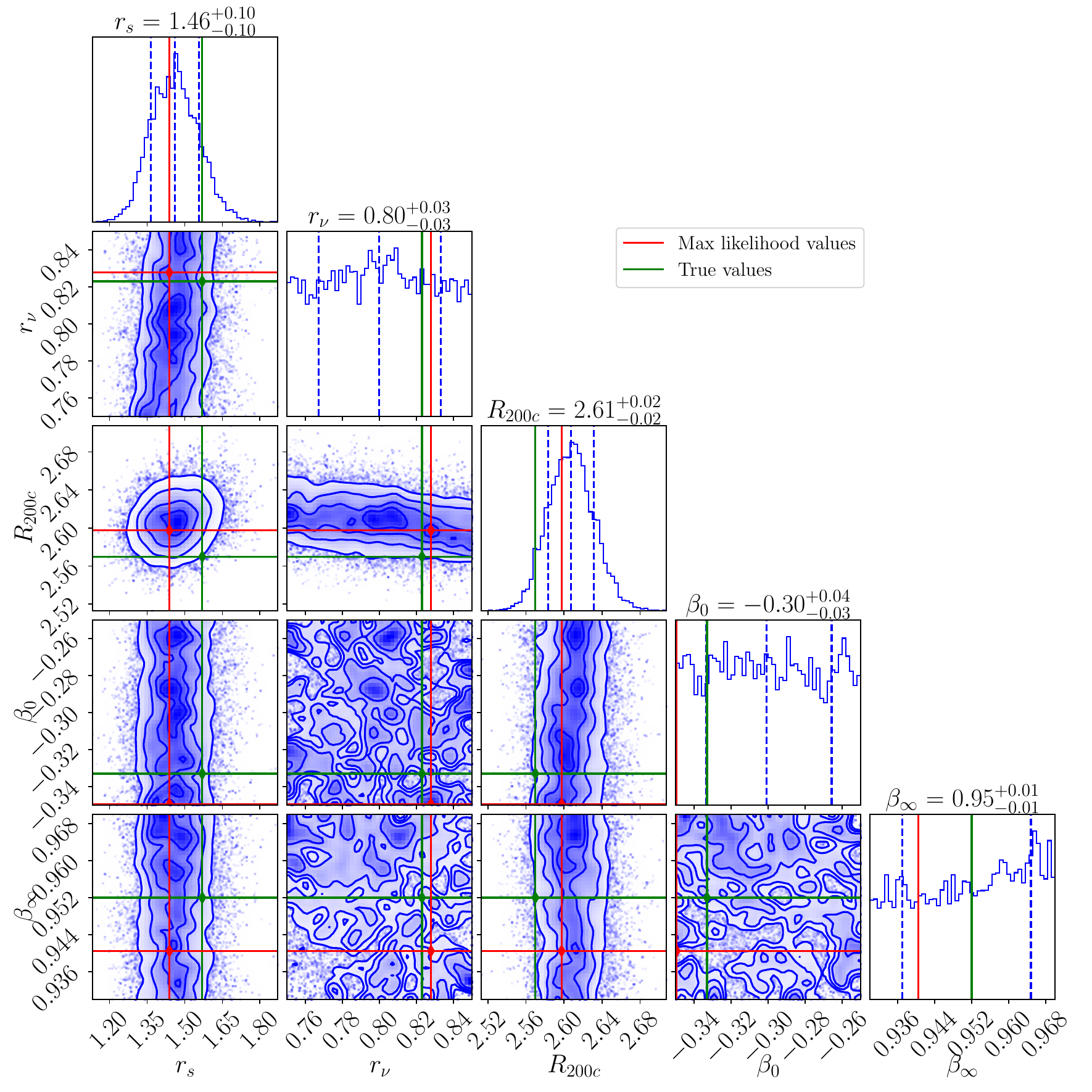}
    \caption{The full free parameter posterior distribution for the 5000-member mock galaxy cluster analysed through $\mathcal{L}_\mathrm{tot}'=\mathcal{L}_\mathrm{tot}(\Delta_\mathrm{GRS}=0)$ with tight priors (see $\mathcal{L}'_\mathrm{tot}$ - tight entry in Table \ref{tab.priors}) on $r_\nu$, $\beta_0$, and $\beta_\infty$. See Figure \ref{fig.gragasfit} for further details.}
    \label{fig.tightposterior}
\end{figure}

\begin{figure}
    \centering
    \includegraphics[width=\linewidth]{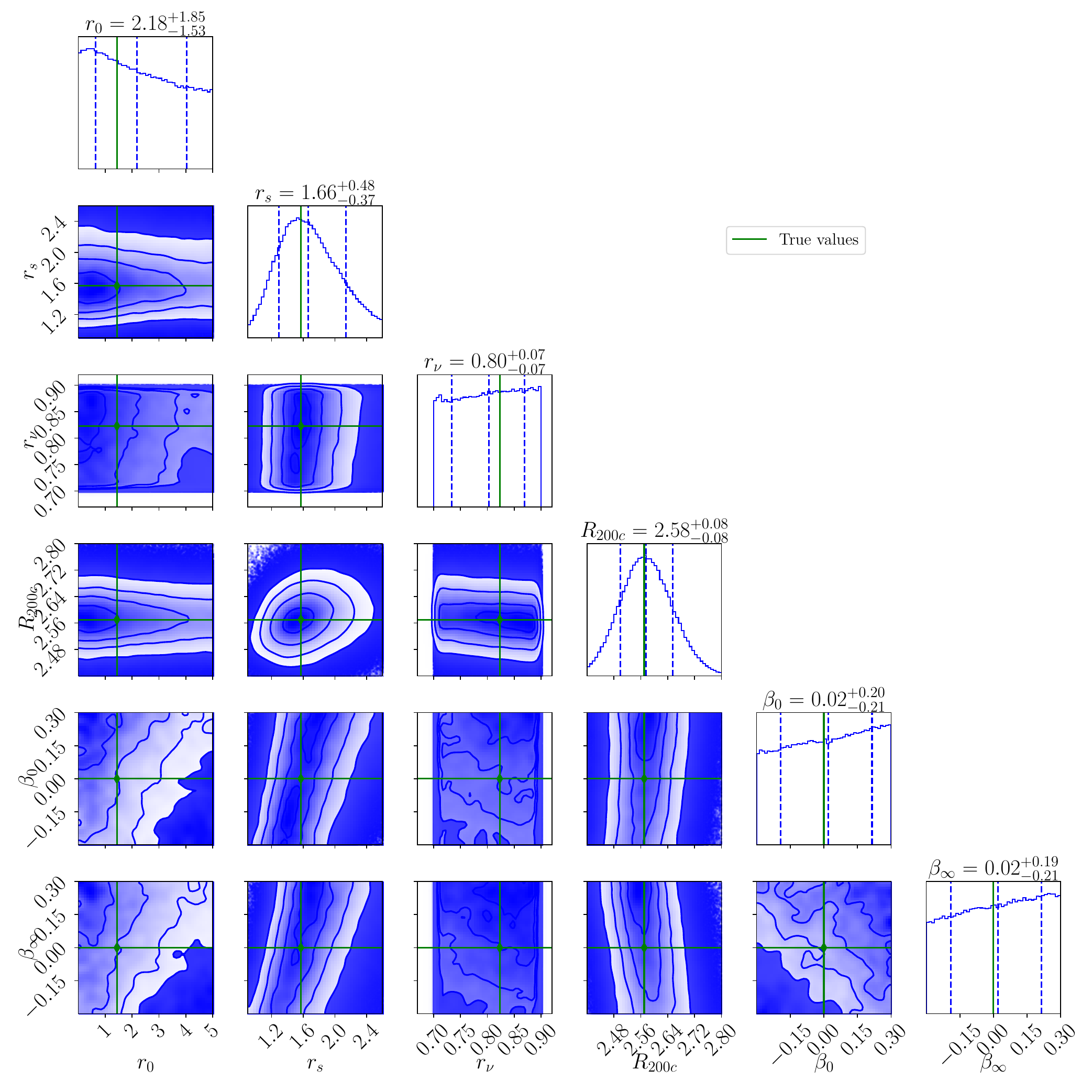}
    \caption{Stacked free parameter posterior distribution of the 1000-member mock galaxy cluster batch with $\beta_0=\beta_\infty=0$, analysed with $\mathcal{L}_\mathrm{tot}$ for the gaussianity test. See Figure \ref{fig.gragasfit} for further details.}
    \label{fig.isoposterior}
\end{figure}

We report supplementary corner plots of the \texttt{GRAGAS} analysis with the different likelihoods and priors adopted. In Figure \ref{fig.largeposterior} we show the full posterior distribution from the analysis with $\mathcal{L}_\mathrm{tot}'$ of the 5000-members cluster batch presented in section \ref{subsec.companionanalysis}, without prior restrictions (see $\mathcal{L}'_\mathrm{tot}$ entry in Table \ref{tab.priors}). Such analysis contributed to test the condition $\mathcal{L}_\mathrm{tot}(r_\mathrm{0, best},\vec{\theta}_\mathrm{best}) > \mathcal{L}_\mathrm{tot}'(\vec{\theta}_\mathrm{best}')=\max\{\mathcal{L}_\mathrm{tot}'(\vec{\theta}')\}$ (sections \ref{subsec.validation}, \ref{subsec.companionanalysis}). In Figure \ref{fig.tightposterior} we show the full posterior distribution of a single 5000-member cluster from the tight-prior analysis (see $\mathcal{L}'_\mathrm{tot}$ - tight entry in Table \ref{tab.priors}) presented in section \ref{subsec.companionanalysis} and Figure \ref{fig.massbias}. In Figure \ref{fig.isoposterior} we show the stack of the free parameters posterior distributions from the isotropic ($\beta_0=\beta_\infty=0$) batch, employed to test the gaussianity assumption in section \ref{subsec.likassumption}.

\section{Priors table}

In Table \ref{tab.priors}, we report the priors employed in our \texttt{GRAGAS} analysis for each choice of likelihood. All priors are uniform. 

\begin{table}
    \centering
    \caption{Intervals of the \texttt{GRAGAS} priors used with different likelihood functions.}
    \begin{tabular}{ccccccc}
    \toprule
    Likelihood & $r_0$ [Mpc] & $r_\mathrm{s}$ [Mpc] & $r_\nu$ [Mpc] & $R_\mathrm{200c}$ [Mpc] & $\beta_0$ & $\beta_\infty$ \\
    \midrule
    $\mathcal{L}_\mathrm{tot}$ & [$0,5$] & [$0.6, 2.1$] & [$0.7, 0.9$] & [$0.6, 3$] & [$-0.35, 0.35$] & [$0.6,1$] \\
    $\mathcal{L}'_\mathrm{tot}$ & - & [$0.6, 2.1$] & [$0.7, 0.9$] & [$0.6, 3$] & [$-0.35, 0.35$] & [$0.6,1$] \\
    $\mathcal{L}'_\mathrm{tot}$ - tight & - & [$0.6, 2.1$] & [$0.75, 0.85$] & [$0.6, 3$] & [$-0.35, -0.25$] & [$0.92,0.97$] \\
    \bottomrule
    \end{tabular}
    \label{tab.priors}
\end{table}

\end{appendix}

\end{document}